\documentclass[aps,prl,10pt,twocolumn,nofootinbib,superscriptaddress]{revtex4-2}

\usepackage{amsmath}
\usepackage{mathrsfs}
\usepackage{mathtools}
\usepackage{graphicx}
\usepackage[dvipsnames]{xcolor}

\definecolor{pdarkblue}{rgb}{0.1797, 0.1875, 0.5703}
\usepackage{hyperref}
\hypersetup{
    colorlinks = true,
    citecolor = pdarkblue,
    linkcolor = pdarkblue,
    urlcolor = pdarkblue,
}

\usepackage{indentfirst}
\usepackage{authoraftertitle}
\usepackage{orcidlink}
\usepackage[varg]{txfonts}
\usepackage{newtxtext}
\usepackage{bm}
\usepackage{titlesec}

\allowdisplaybreaks

\AtBeginDocument{
\fontsize{10.5pt}{12.36pt}\selectfont
\fontdimen2\font = 2.9pt 
}

\titleformat*{\section}{\centering\fontsize{10.5pt}{\baselineskip}\selectfont\bfseries}
\titleformat*{\subsection}{\centering\fontsize{10.5pt}{\baselineskip}\selectfont\bfseries}
\titleformat*{\subsubsection}{\centering\fontsize{10.5pt}{\baselineskip}\selectfont\itshape}

\titlespacing*{\section}{\linewidth}{3em}{0.4em}
\titlespacing*{\subsection}{\linewidth}{1.5em}{0.4em}
\titlespacing*{\subsubsection}{\linewidth}{1.5em}{0.4em}

\newlength{\sectionsep}
\titleformat{\paragraph}[runin]{\itshape}{}{0pt}{}[.---\ignorespaces]
\titlespacing{\paragraph}{\parindent}{\sectionsep}{0em}

\newenvironment{green}{\begingroup}{\endgroup}

\begin{document}

\newcommand{\kB}{k_{\mathrm{B}}}
\newcommand{\T}[1]{T_{\mathrm{#1}}}
\newcommand{\intX}[1]{\int_{\mathcal{X}}\!d\bm{#1}}
\newcommand{\intXX}[2]{\int_{\mathcal{X}\times\mathcal{X}}\!\!\!d\bm{#1}d\bm{#2}} 
\newcommand{\Bullet}{\hspace{0.1em}\mathord{\cdot}\hspace{0.1em}}
\newcommand{\Th}[1]{\theta_{\mathrm{#1}}}
\newcommand{\uspin}{\mathord{\uparrow}}
\newcommand{\dspin}{\mathord{\downarrow}}
\newcommand{\MS}{\mathrm{m}}
\newcommand{\US}{\mathrm{u}}
\newcommand{\piT}[1]{\pi\text{\raisebox{-0.15em}{${}_{#1}$}}}

\title{Universal microscopic picture of Mpemba effects based on microstate comparisons}
\author{Naruo Ohga}
\email{naruo.ohga@ubi.s.u-tokyo.ac.jp}

\affiliation{Department of Physics, Graduate School of Science, Kyoto University, Kyoto 606-8502, Japan}
\affiliation{Universal Biology Institute, Graduate School of Science, The University of Tokyo, 7-3-1 Hongo, Bunkyo-ku, Tokyo 113-0033, Japan}
\author{Hisao Hayakawa}
\affiliation{Center for Gravitational Physics and Quantum Information, Yukawa Institute for Theoretical Physics, Kyoto University, Kyoto 606-8502, Japan}
\author{Sosuke Ito}
\affiliation{Department of Physics, Graduate School of Science, The University of Tokyo, 7-3-1 Hongo, Bunkyo-ku, Tokyo 113-0033, Japan}
\affiliation{Universal Biology Institute, Graduate School of Science, The University of Tokyo, 7-3-1 Hongo, Bunkyo-ku, Tokyo 113-0033, Japan}
\date{\today}

\begin{abstract}
Mpemba effects (MPEs), where one initial condition overtakes another, present intriguing anomalies in relaxation processes. Despite their observation across diverse systems and significant fundamental and practical implications, a universal microscopic understanding remains unsettled. \begin{green}In this Letter, we address this gap for the MPE defined through comparison of two initial distributions in general classical systems.
Specifically, we introduce the concept of \textit{microstate MPE}, which compares two microstates, and show that this concept is the universal microscopic behavior underlying the MPE\@. The microstate MPE can be interpreted as metastability of one microstate relative to another. Our findings thus offer a universal microscopic characterization of the MPE based on this ``relative metastability.''\end{green} Furthermore, our result serves as a tool for identifying the microstates that contribute to the MPE in experiments and numerical simulations. We illustrate our framework with a single-particle system and a ferromagnetic Ising model, thereby demonstrating its practical applicability.
\end{abstract}



\maketitle

Relaxation processes are omnipresent in nature, daily life, and industry, often revealing intriguing and complex phenomena. Among these, the Mpemba effect (MPE)---where hot water freezes faster than cold water under certain conditions---stands out~\cite{Mpemba1969Cool,Teza2026SpeedupsInNonequilibrium}. Recently, similar effects have been identified across a wide range of systems, including many-body particle systems~\cite{Lasanta2017WhenTheHotterCools,Megias2022KineticTheory,Santos2020MpembaEffect,Takada2021Mpemba,Megias2022ThermalVersusEntropic,Torrente2019LargeMpembaLikeEffect,Biswas2020Mpemba,Mompo2021MemoryEffects,Gonzalez2021MpembaLike,Gonzalez2021TimeDependent,Biswas2021MpembaEffect,Biswas2022MpembaEffect,Megias2022MpembaLike,Takada2021HomogeneousCooling,Patron2021StrongNonexponential,Zuk2022TransientDynamics,Patron2023NonEquilibrium,Ghosh2024SimulationsOfMpemba}, classical spin systems~\cite{Vadakkayil2021ShouldAHotterParamagnet,Chatterjee2024MpembaEffect,Das2023PerspectivesOnAFewPuzzles,Ghosh2024SimulationsOfMpemba,Yang2020NonMarkovianMpemba,Zhang2022TheoreticalModel,Holtzman2022LandauTheory,BaityJesi2019MpembaEffect,Yang2022MpembaEffect,Teza2023EigenvalueCrossing,Israel2019PRX}, a single Langevin particle~\cite{Lu2017NonequilibriumThermodynamics,Kumar2020ExponentiallyFaster,Kumar2022AnomalousHeating,Chtrite2021TheMetastableMpemba,Walker2022MpembaEffect,Walker2021AnomalousThermal,Deguenther2022AnomalousRelaxation,Biswas2023MpembaEffect1,Biswas2023MpembaEffect2,Schwarzendahl2022AnomalousCooling,Teza2023RelaxationShortcuts,Walker2023OptimalTransport,Tian2025ExperimentalStudy,Biswas2025MpembaEffect,Liu2026PredictingTheConditions,Liu2026TheMpembaEffect,Hayakawa2026MpembaEffect}, small discrete-state systems~\cite{Lu2017NonequilibriumThermodynamics,Israel2019PRX,Busiello2021InducingAndOptimizing,Teza2023RelaxationShortcuts,Walker2023OptimalTransport,Biswas2024MpembaEffect,Van2025ThermomajorizationMpemba}, quantum systems~\cite{Ares2025TheQuantumMpemba,Nava2019LindbladDissipative,Ares2023EntanglementAsymmetry,Yamashika2024EntanglementAsymmetry,Rylands2024MicroscopicOrigin,Joshi2024ObservingTheQuantum,Liu2024SymmetryRestoration,Chatterjee2023QuantumMpemba,Chatterjee2024Multiple,Shapira2024Inverse,Wang2024MpembaEffects,Strachan2024NonMarkovianQuantum,Nava2024MpembaEffects,Moroder2024ThermodynamicsOfTheQuantum,Longhi2024PhotonicMpemba,Chang2024ImaginaryTime}, and various mesoscopic and macroscopic experimental setups~\cite{Greaney2011MpembaLike,Ahn2016ExperimentalVerifications,Chorazewski2023TheCuriousCase,Lv2023EffectsOfMolecularWeight,Dekhtyar2023ObservationOfAPlasma,Liu2023MpembaEffectInCrystallization,Tian2025ExperimentalStudy}. The MPE has emerged as a captivating topic in nonequilibrium statistical physics, driven by both its fundamental significance and potential technological applications. Harnessing MPEs could revolutionize the engineering of accelerated relaxation processes~\cite{Pemartin2024ShortcutsOf,Gal2020Precooling,Gonzalez2021SlowGrowth,Ivander2023Hyperacceleration,Carollo2021ExponentiallyAccelerated,Bao2022AcceleratingRelaxation,Kochsiek2022Accelerating,Chittari2023GeometricApproach,Nava2025PontusMpemba}, such as rapid material equilibration~\cite{Gonzalez2021SlowGrowth,Ivander2023Hyperacceleration}, enhanced heat engine performance~\cite{Cao2022FastFunctionalization,Lin2022PowerStatistics}, and accelerated quantum computing~\cite{Kochsiek2022Accelerating,Joshi2024ObservingTheQuantum}.

\begin{green}These modern MPEs are not limited to thermal relaxations but are defined more generally by comparing two initial conditions and monitoring a characteristic quantity. The two initial conditions may be hot and cold equilibrium states~\cite{Lu2017NonequilibriumThermodynamics,Israel2019PRX}, but they could also be out of equilibrium~\cite{Lasanta2017WhenTheHotterCools,Torrente2019LargeMpembaLikeEffect,BaityJesi2019MpembaEffect,Schwarzendahl2022AnomalousCooling,Biswas2024MpembaEffect,Chatterjee2023QuantumMpemba,Carollo2021ExponentiallyAccelerated,Nava2025PontusMpemba}. The MPE is present when one initial condition overtakes the other in terms of a quantity of interest, such as a nonequilibrium temperature~\cite{Lasanta2017WhenTheHotterCools,Megias2022ThermalVersusEntropic}, energy~\cite{BaityJesi2019MpembaEffect,Biswas2020Mpemba}, or a distance from the final state~\cite{Lu2017NonequilibriumThermodynamics}. Combinations of these initial conditions and monitored quantities lead to diverse MPEs in the literature.\end{green}

\begin{green}A unified understanding of this variety of MPEs, independent of specific systems, has been pursued mainly at two levels. At the macroscopic phenomenological level, unified frameworks have been proposed, such as dynamical systems of temperature and other kinetic variables~\cite{Lasanta2017WhenTheHotterCools,Torrente2019LargeMpembaLikeEffect,Santos2020MpembaEffect,Takada2021Mpemba,Megias2022ThermalVersusEntropic,Megias2022KineticTheory}, modified Newton's law~\cite{Santos2024MpembaMeets,Santos2025TimeDelayed,Lin2026MacroscopicThermodynamic}, and Landau theory~\cite{Holtzman2022LandauTheory,Zhang2022TheoreticalModel}. Meanwhile, when we start with microscopic descriptions, the various definitions of MPE have been unified through eigenmode analysis~\cite{Lu2017NonequilibriumThermodynamics,Israel2019PRX}, resource theory~\cite{Van2025ThermomajorizationMpemba,Summer2026ResourceTheoretical,Alyuruk2025ThermodynamicLimits}, typicality~\cite{Bao2026InitialState}, and macroscopic slow observables~\cite{Pemartin2024ShortcutsOf,Pomares2026UnravelingAnomalous,Yaacoby2026UnderstandingTheMpemba}. While these theories allow for unified formulations of the MPE, a unified understanding of what microscopic mechanism underlies MPEs is a separate problem, crucial for uniformly analyzing and harnessing MPEs across various systems. 

Existing answers to this microscopic question remain scattered, with even seemingly contradictory observations. For example, Ref.~\cite{Lu2017NonequilibriumThermodynamics} proposed a microscopic mechanism based on a metastable potential minimum, in which the initially colder system is more likely to be trapped than its hotter counterpart. However, recent results show that metastability is neither necessary nor sufficient for MPEs of a particle in a one-dimensional potential~\cite{Walker2021AnomalousThermal,Biswas2023MpembaEffect1,Biswas2023MpembaEffect2,Biswas2025MpembaEffect,Liu2026PredictingTheConditions}. MPEs in spin systems were also initially explained in terms of metastability~\cite{Lu2017NonequilibriumThermodynamics}, but they were later attributed to the evolution of the correlation length~\cite{BaityJesi2019MpembaEffect,Das2023PerspectivesOnAFewPuzzles,Chatterjee2024MpembaEffect,Ghosh2024SimulationsOfMpemba}.
More recently, attempts have been made to find unifying microscopic structural conditions for MPEs, such as conditions on the configuration of walls (boundaries) in one-dimensional particle systems~\cite{Liu2026TheMpembaEffect,Liu2026PredictingTheConditions,Sane2026MpembaEffect} and conditions for each triplet of levels in general $N$-level systems~\cite{Avitan2026NecessaryConditions}. However, these structural conditions may not lead to an understanding of how MPEs emerge microscopically.\end{green}

\begin{green}In this Letter, we propose a universal microscopic picture underlying
MPEs by developing a rigorous mathematical framework focused on individual
microstates. 
Specifically, we define the microscopic behavior for a microstate pair, termed the \textit{microstate MPE}, and use it to derive a necessary and sufficient condition for the MPE\@.
The microstate MPE is interpreted as a refined concept of metastability that encompasses, but is broader than, the metastable energy landscapes discussed in the literature as an origin of MPEs~\cite{Lu2017NonequilibriumThermodynamics,Chtrite2021TheMetastableMpemba,Walker2021AnomalousThermal,Biswas2023MpembaEffect1,Biswas2025MpembaEffect}. Therefore, our result provides a unified understanding of MPEs based on metastability. In addition to this conceptual advance, our result also provides a practical tool for analyzing the microscopic contribution to the MPE in experiments and numerical simulations by decomposing the MPE into contributions from each microstate pair, as demonstrated with a single-particle system and the Ising model. Our framework is applicable to broad classes of initial distributions, dynamics, and monitored quantities.\end{green}


\paragraph{Setup and definition of the ensemble MPE}

Let us start with a very general setup: we take a few- or many-body classical stochastic system whose microstate is written as a vector $\bm{x} \equiv (x_{1},x_{2},\dots)$. The vector may be high-dimensional in many-body systems, and its components may take discrete or continuous values. We write the set of all possible microstates as $\mathcal{X} \ni \bm{x}$. At time $0$, we prepare the system in an initial state $\bm{y} \in \mathcal{X}$ sampled from a specified initial distribution. The system then undergoes a stochastic time evolution. We write the probability of being in $\bm{x}$ at time $t$ conditional on being in $\bm{y}$ at time 0 as $P_{t}(\bm{x}\vert\bm{y})$, which satisfies $\intX x\,P_{t}(\bm{x}\vert\bm{y}) = 1$. Here and throughout, a probability distribution refers to a probability density function for continuous systems and a probability mass function for discrete systems, and the volume integral $\intX x$ should be replaced with the sum $\sum_{\bm{x} \in \mathcal{X}}$ for discrete systems. 

\begin{green}Our results do not rely on any specific properties of the system or dynamics and are valid whenever the conditional probability $P_{t}(\bm{x}\vert\bm{y})$ is well-defined and smooth in $t$. For example, the process may relax to an equilibrium or a nonequilibrium steady state, or it may be subject to time-dependent driving. The process may be overdamped or underdamped.\end{green} The time evolution may be non-Markovian, as long as the system retains no memory of times $t < 0$, in which case $P_{t}(\bm{x}\vert\bm{y})$ is determined by the state $\bm{y}$ at $t = 0$. 

The MPE---which we call the \textit{ensemble MPE} for clarity---is formulated by comparing two initial distributions and monitoring a quantity of interest~\cite{Lu2017NonequilibriumThermodynamics,Lasanta2017WhenTheHotterCools}. \begin{green}Our results can be established for a broad range of initial distributions and monitored quantities. However, to make the exposition concrete, the main text focuses on MPEs in an equilibrium setting while monitoring energy, leaving other formulations to the End Matter.\end{green}

In this specific formulation, we define $\epsilon(\bm{x})$ as the system energy in microstate $\bm{x}$, which includes all potential, interaction, and kinetic energy. The Gibbs distribution at temperature $T$ is $\piT T(\bm{x}) \coloneqq \exp\{-[\epsilon(\bm{x})-F_{T}]/\kB T\}$, where $F_{T} = -\kB T\ln\intX x\exp[-\epsilon(\bm{x})/\kB T]$, and $\kB$ is the Boltzmann constant. We compare two initial temperatures $T = \T L,\T H$ with $\T H > \T L$. We write the probability distribution at time $t$ with the initial temperature $T$ as $p_{t}^{T}(\bm{x}) \coloneqq \intX y\,P_{t}(\bm{x}\vert\bm{y})\piT T(\bm{y})$. We monitor the average energy at time $t$, given by $E_{t}(T) \coloneqq \intX x\,p_{t}^{T}(\bm{x})\epsilon(\bm{x})$. 
To fix the physical situation, we assume that $\lim_{t \to \infty}p_{t}^{T}(\bm{x}) = \piT{\T B}(\bm{x})$ from any initial $T$, where $\T B$ denotes a bath temperature satisfying $\T H > \T L > \T B$, while this convergence is not mathematically necessary for our results. 

\begin{figure}
\centering \includegraphics[width = 1\columnwidth,page = 1]{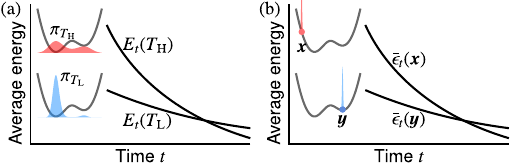}
\caption{Illustration of concepts. (a) Ensemble MPE, defined by the crossing of average energies from two initial Gibbs ensembles $\piT{\T H}$ and $\piT{\T L}$. (b) Microstate MPE, defined by the crossing of average energies from two initial conditions concentrated on single microstates $\bm{x}$ and $\bm{y}$.}
\label{fig:concept} 
\end{figure}

We say that \textit{an ensemble MPE with initial temperatures $\T L$ and $\T H$ is present at time $t$} if 
\begin{equation}
E_{t}(\T L) > E_{t}(\T H).
\label{eq:ensemble_def}
\end{equation}
Note that $E_{0}(\T L) < E_{0}(\T H)$ at the initial time $0$ due to the positivity of the heat capacity for Gibbs distributions. This definition can be depicted as the crossing of two curves in Fig.~\ref{fig:concept}(a). This comparison of two initial Gibbs distributions is standard in the literature~\cite{Lu2017NonequilibriumThermodynamics,Israel2019PRX,Busiello2021InducingAndOptimizing,Chtrite2021TheMetastableMpemba,Walker2021AnomalousThermal,Kumar2020ExponentiallyFaster,Kumar2022AnomalousHeating,Holtzman2022LandauTheory}, and the average energy has served as a practical signature of MPEs~\cite{Biswas2020Mpemba,Biswas2022MpembaEffect,BaityJesi2019MpembaEffect,Vadakkayil2021ShouldAHotterParamagnet,Chatterjee2024Multiple,Das2023PerspectivesOnAFewPuzzles,Chatterjee2024MpembaEffect}, particularly in many-body systems. 

\begin{green}The average energy is not guaranteed to decrease monotonically during a cooling process, which is sometimes considered a drawback of defining the MPE by average energy~\cite{Megias2022ThermalVersusEntropic}. Nevertheless, the monotonicity is often retained, in which case Eq.~\eqref{eq:ensemble_def} gives a reasonable definition. Otherwise, monotone quantities~\cite{Van2025ThermomajorizationMpemba} such as the Kullback--Leibler (KL) divergence~\cite{Lu2017NonequilibriumThermodynamics} are preferable, which we address in the End Matter.\end{green}

\paragraph{Main result: Universal microscopic picture of MPE}

To establish our main result, we first introduce our key concept, the \textit{microstate MPE}, which compares two microstates rather than two ensembles. Consider preparing the system in a single fixed microstate $\bm{y}$ at time $0$. After evolving the system, the average energy at time $t$ is written as $\bar{\epsilon}_{t}(\bm{y}) \coloneqq \intX x\,\epsilon(\bm{x})P_{t}(\bm{x}\vert\bm{y})$. Using this average, we say that \textit{a microstate MPE between states $\bm{x}$ and $\bm{y}$ is present at time $t$} if $\epsilon(\bm{x})-\epsilon(\bm{y})$ and $\bar{\epsilon}_t(\bm{x})-\bar{\epsilon}_t(\bm{y})$ have opposite signs, or equivalently, 
\begin{equation}
c_{t}(\bm{x},\bm{y}) \coloneqq \bigl[\bar{\epsilon}_t(\bm{x})-\bar{\epsilon}_t(\bm{y})\bigr][\epsilon(\bm{x})-\epsilon(\bm{y})] < 0.
\label{eq:microstate_def}
\end{equation}
Since $\bar{\epsilon}_0(\bm{x}) = \epsilon(\bm{x})$ and $\bar{\epsilon}_0(\bm{y}) = \epsilon(\bm{y})$, this definition can be illustrated as the crossing of two curves in Fig.~\ref{fig:concept}(b). This definition compares the relaxation processes initiated from two microstates, $\bm{x}$ and $\bm{y}$.

This definition leads us to our main result, which relates the ensemble MPE and the microstate MPE in an ``if and only if'' manner. For a fixed time $t$ and \begin{green}a temperature window $[T_{1},T_{2}]$,\end{green} the following two statements are equivalent: \textit{(a) The ensemble MPE occurs at time $t$ for at least one pair of initial temperatures $\T H,\T L \in [T_{1},T_{2}]$; (b) The average of $c_{t}(\bm{x},\bm{y})$, 
\begin{equation}
C_{t}(T) \coloneqq \intXX xy\,c_{t}(\bm{x},\bm{y})\piT T(\bm{x})\piT T(\bm{y}),
\label{eq:main-result}
\end{equation}
is negative for at least one temperature $T \in (T_{1},T_{2})$}. Statement (b) means that negative $c_t(\bm{x},\bm{y})$ dominates the average, or more intuitively, the microstate MPE is prevalent among state pairs.
\begin{green}The temperature window may be chosen narrowly to analyze the ensemble MPE in a specific temperature range, or chosen broadly to discuss whether the ensemble MPE exists at all.\end{green}

\begin{green}This result is mathematically proved by combining two observations. First, the fluctuation--dissipation relation gives $C_{t}(T) = 2\kB T^{2}[\partial E_{t}(T)/\partial T]$, where $\partial E_{t}(T)/\partial T$ describes a response to a perturbation of the initial temperature $T$. Second, the negative response $\partial E_{t}(T)/\partial T < 0$ is a differential expression of the ensemble MPE\@. See Supplemental Material (SM)~\cite{SM} for further details.\end{green}

\nocite{Risken1989FokkerPlanck,Kemeny1960FiniteMarkov,Ben2026MpembaEffect}

This main result has both conceptual and practical implications. Conceptually, it provides a universal microscopic understanding of the ensemble MPE\@. The ensemble MPE is necessarily accompanied by microstate MPEs of microstate pairs. For concreteness, consider microstates whose energy is higher than the final equilibrium energy at $\T B$, which are typical unless $\T B$ is too high. The microstate MPE is then characterized by higher-energy states dissipating energy more rapidly, while lower-energy states retain their energy longer. When this behavior appears across many microstate pairs, the ensemble MPE can exist. This establishes an intuitive understanding of the ensemble MPE, not immediately apparent from the original definition in Eq.~\eqref{eq:ensemble_def}.

\begin{figure}
\includegraphics[width = 1\columnwidth,page = 2]{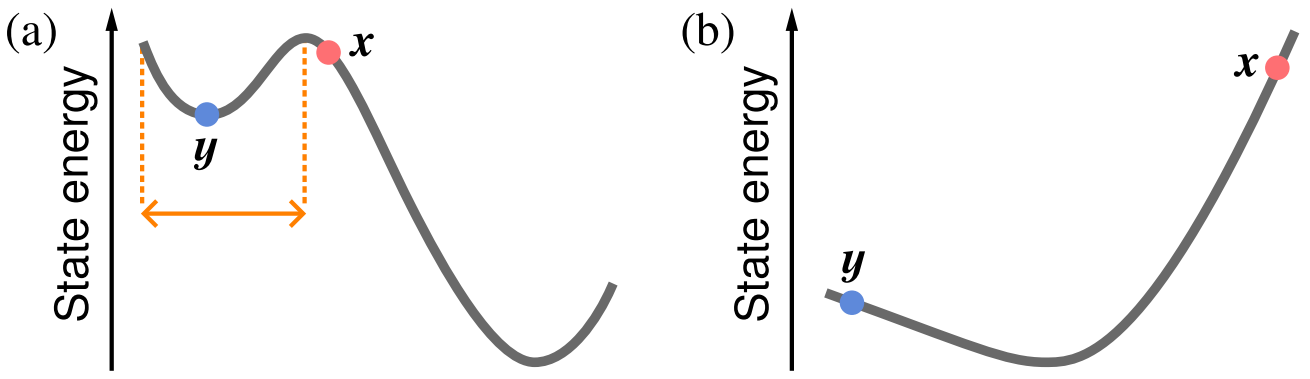} 
\caption{\begin{green}Relation between the metastability of the energy landscape and the ``relative metastability'' in the sense of the microstate MPE\@. (a) Microstate MPE arising from a metastable landscape. The left part of the landscape (orange) forms a metastable well. The microstate MPE is likely to arise between microstates $\bm{x}$ and $\bm{y}$. (b) Microstate MPE taking place without a metastable landscape. The relaxation speeds differ in the left and right paths (depicted by the difference in the slope of the landscape), which causes the microstate MPE\@.\end{green} 
\label{fig:metastability}}
\end{figure}

\begin{green}This picture is highlighted further by interpreting a microstate MPE as a ``relative metastability'' between the two microstates. Consider a pair $(\bm{x} ,\bm{y})$ showing a microstate MPE with $\epsilon(\bm{x}) > \epsilon(\bm{y})$. We can regard the state $\bm{y}$ as more metastable than the state $\bm{x}$, and the state $\bm{x}$ as more unstable than the state $\bm{y}$, because the system initialized in $\bm{y}$ loses energy more slowly than the system initialized in $\bm{x}$. Our result shows that this relative metastability always underlies the ensemble MPE\@.

This relative metastability includes and generalizes the metastability in the energy landscape. The microstate MPE includes the metastability of the energy landscape because it is likely to arise between a state $\bm{y}$ near the bottom of a metastable region and a state $\bm{x}$ outside the region [Fig.~\ref{fig:metastability}(a)], since $\bm{x}$ has higher energy but relaxes more rapidly. On the other hand, the microstate MPE is more general and can arise even when neither $\bm{x}$ nor $\bm{y}$ is in a metastable region of the energy landscape. For example, the microstate MPE can occur when the relaxation from $\bm{y}$ is slower than the relaxation from $\bm{x}$ due to the difference in the slope of the potential [Fig.~\ref{fig:metastability}(b)]. While the metastability of the energy landscape does not always underlie the ensemble MPE~\cite{Walker2021AnomalousThermal,Biswas2023MpembaEffect1,Biswas2025MpembaEffect}, the relative metastability always does, as ensured by our main result. Hence, relative metastability is better suited to explaining the ensemble MPE than a metastable energy landscape\@.\end{green}

From a practical perspective, the main result helps analyze the contributions of individual microstate pairs to ensemble MPEs in numerical simulations and experimental setups, such as in Refs.~\cite{Kumar2020ExponentiallyFaster,Kumar2022AnomalousHeating,Tian2025ExperimentalStudy}. From Eq.~\eqref{eq:main-result}, we can interpret $c_{t}(\bm{x},\bm{y})\piT T(\bm{x})\piT T(\bm{y})$ as the contribution of the state pair $(\bm{x},\bm{y})$ to the ensemble MPE\@. In particular, pairs with large negative values of $c_{t}(\bm{x},\bm{y})\piT T(\bm{x})\piT T(\bm{y})$ constitute major contributions to the ensemble MPE\@. Therefore, by calculating $c_{t}(\bm{x},\bm{y})\piT T(\bm{x})\piT T(\bm{y})$ from the average energy $\bar{\epsilon}_t(\bm{x})$ over trajectories of the cooling process, one can identify pairs of states that have dominant contributions to the ensemble MPE\@. We demonstrate this application below.

We note that our approach can be combined with the routinely used eigenmode expansion for analyzing MPEs~\cite{Lu2017NonequilibriumThermodynamics} for Markovian dynamics. In the long-time regime, we can evaluate $c_{t}(\bm{x},\bm{y})$ using the dominant eigenmodes, as detailed in the SM~\cite{SM}. This enables us to characterize the microscopic behavior behind the ensemble MPE without solving the full time evolution.

\begin{green}
\paragraph{Example 1: Single-particle system}

We present a proof-of-concept example using a single particle in a one-dimensional potential. This class of systems has served as a prototype for studying MPEs~\cite{Kumar2020ExponentiallyFaster,Kumar2022AnomalousHeating,Lu2017NonequilibriumThermodynamics,Chtrite2021TheMetastableMpemba,Walker2021AnomalousThermal,Walker2022MpembaEffect,Schwarzendahl2022AnomalousCooling,Deguenther2022AnomalousRelaxation,Biswas2023MpembaEffect1,Biswas2023MpembaEffect2,Teza2023RelaxationShortcuts,Walker2023OptimalTransport,Tian2025ExperimentalStudy,Biswas2025MpembaEffect,Liu2026PredictingTheConditions,Liu2026TheMpembaEffect}, and it has been experimentally realized using a colloidal particle~\cite{Kumar2020ExponentiallyFaster,Kumar2022AnomalousHeating} and an optically levitated nanoparticle~\cite{Tian2025ExperimentalStudy}. We employ a simple V-shaped potential without metastable minima from Ref.~\cite{Biswas2023MpembaEffect2}. Let $x$ denote a dimensionless position variable, and take the state space to be $\mathcal{X} = [-4,4]$ with reflecting boundaries. We set the energy as $\epsilon(x) = -4x$ for $x\leq0$ and $\epsilon(x) = 16x$ for $x > 0$, as shown in the inset of Fig.~\ref{fig:continuous}(a). Assuming Markovian dynamics, the conditional probability density $P_{t}(x\vert y)$ is determined by the Fokker--Planck equation, $\partial_{t}P_{t}(x\vert y) = \partial_{x}[P_{t}(x\vert y)\partial_{x}\epsilon(x)]+\kB\T B\partial_{x}^{2}P_{t}(x\vert y)$, with the initial condition $P_{0}(x\vert y) = \delta(x-y)$. We use $\kB\T B=1$.

\begin{figure}[t]
\includegraphics[width = 1\columnwidth]{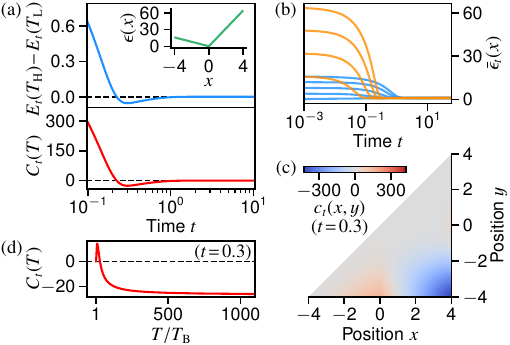} 
\caption{\begin{green}Our framework applied to a Brownian particle in a one-dimensional potential. We fix $\kB\T B = 1$ throughout. (a) Existence of the ensemble MPE\@. The upper panel directly shows it by a negative energy difference $E_{t}(\T H)-E_{t}(\T L)$ for $(\kB\T H,\kB\T L) = (2000,200)$. The lower panel shows it indirectly, through our main result, by the negativity of $C_{t}(T)$ for $\kB T = 1000$. The inset shows the potential function. (b) Presence of the microstate MPE, shown by crossings of the average energies $\bar{\epsilon}_{t}(x)$. For better visibility, we plot $\bar{\epsilon}_{t}(x)$ for only integer values of $x$, and we use orange for $x\geq0$ and blue for $x < 0$. (c) The measure of microstate MPEs $c_{t}(x,y)$ at $t = 0.3$. We only show $x\geq y$ since the measure is symmetric, $c_{t}(x,y) = c_{t}(y,x)$. Blue indicates negative values, i.e., the existence of microstate MPE\@. (d) The average of $c_t(x,y)$ at $t=0.3$ over $\piT{T}(x)\piT{T}(y)$, denoted by $C_t(T)$, becomes negative for a wide range of $T$. This negativity is equivalent to the existence of the ensemble MPE.\end{green}
\label{fig:continuous}}
\end{figure}

This system exhibits the ensemble MPE [Fig.~\ref{fig:continuous}(a)], and we analyze its microscopic contribution based on our framework. First, we plot the average energy $\bar{\epsilon}_{t}(x)$ for representative initial states $x$ in Fig.~\ref{fig:continuous}(b). The average energies $\bar{\epsilon}_{t}(x)$ from $x > 0$ (orange) start at higher values than those from $x < 0$ (blue) but reach lower values at later times, leading to microstate MPEs. These microstate MPEs are quantitatively analyzed by plotting $c_{t}(x,y)$ for all pairs of states with $x \geq y$ [Fig.~\ref{fig:continuous}(c)]. The microstate MPE is present between the rightmost region (around $x > 1$) and the leftmost region (around $y < -1$). By averaging this $c_{t}(x,y)$ over $\piT T(x)\piT T(y)$, we obtain $C_{t}(T) < 0$ for a broad range of $T$ [Fig.~\ref{fig:continuous}(d)], and the ensemble MPE exists for any pair of initial temperatures chosen from this range.

This observation uncovers the following mechanism of the ensemble MPE of this system. Trajectories initialized in the rightmost region have initially high energies but quickly relax to the bottom of the potential because the potential is steep for $x > 0$. In contrast, trajectories starting in the leftmost region have moderate initial energies but relax slowly due to the shallow slope in $x < 0$. This is precisely the situation illustrated in Fig.~\ref{fig:metastability}(b). In the language of relative metastability, the leftmost region is metastable relative to the rightmost region in the sense of microstate MPE\@. We emphasize that this relative metastability is present without a metastable energy landscape.\end{green}

\paragraph{Example 2: Ferromagnetic Ising model}

Next, we apply our framework to the more complex system of a ferromagnetic Ising model, in which ensemble MPEs have been found by numerical calculations~\cite{Vadakkayil2021ShouldAHotterParamagnet,Ghosh2024SimulationsOfMpemba,Das2023PerspectivesOnAFewPuzzles,Chatterjee2024MpembaEffect}. We consider a one-dimensional Ising model with $L$ sites with periodic boundary conditions. It has discrete microstates $\bm{x} \equiv (x_{1},\dots,x_{L})$ with $x_{i} = \pm1$. We use the symbols $\mathord{\uparrow} \coloneqq +1$ and $\mathord{\downarrow} \coloneqq -1$. We take the energy of the state $\bm{x}$ to be $\epsilon(\bm{x}) = 1.5\sum_{i = 1}^{L}x_{i}-6\sum_{i = 1}^{L}x_{i}x_{i+1}$, with the convention $L+1\equiv1$. A single-spin flip occurs with a rate $r(\Delta\epsilon) = \exp[-\Delta\epsilon/(2\kB\T B)]$, where $\Delta\epsilon$ is the energy change incurred by the flip. We use a small size $L = 6$, which is favorable for our demonstrative purpose and still sufficient to capture the many-body nature. 
\begin{green}We show in the SM~\cite{SM} that a similar analysis is possible for much larger systems.\end{green}
We use $\kB\T B=1$ throughout.

\begin{figure}
\includegraphics[width = 1\columnwidth]{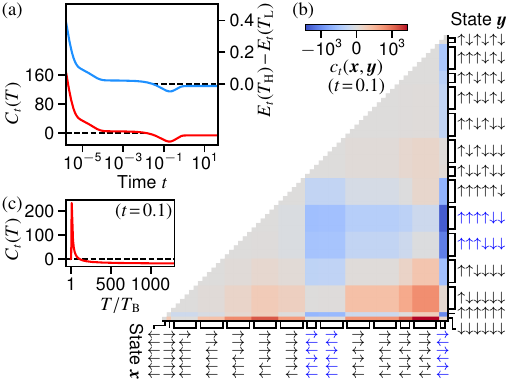} 
\caption{Main results exemplified with a ferromagnetic Ising model. We fix $\kB\T B = 1$ throughout. (a) Existence of the ensemble MPE, observed directly as the negativity of the energy difference $E_{t}(\T H)-E_{t}(\T L)$ for $(\kB\T H,\kB\T L) = (2000,200)$ (blue) and indirectly as the negativity of $C_{t}(T)$ for $\kB T = 1000$ (red). (b) Measure of microstate MPE $c_{t}(\bm{x},\bm{y})$ at $t = 0.1$. Only pairs satisfying $\epsilon(\bm x )\geq \epsilon (\bm y)$ are shown. \begin{green}The states are classified into 14 groups, each consisting of states that are identical up to a cyclic permutation of the spins. We label each group with a representative state. For example, the group labeled $(\uspin\uspin\dspin\uspin\dspin\dspin)$ consists of $(\uspin\uspin\dspin\uspin\dspin\dspin)$, $(\dspin\uspin\uspin\dspin\uspin\dspin)$, $(\dspin\dspin\uspin\uspin\dspin\uspin)$, $(\uspin\dspin\dspin\uspin\uspin\dspin)$, $(\dspin\uspin\dspin\dspin\uspin\uspin)$, and $(\uspin\dspin\uspin\dspin\dspin\uspin)$.\end{green} Groups are sorted from low to high state energy. Blue indicates a negative value of $c_{t}(\bm{x},\bm{y})$, i.e., the microstate MPE, which occurs mainly in the five groups marked with blue labels. (c) By averaging $c_{t}(\bm{x},\bm{y})$ at $t=0.1$ over $\piT T(\bm{x})\piT T(\bm{y})$, we obtain $C_{t}(T) < 0$ for a wide range of $T$, which is equivalent to the existence of the ensemble MPE\@. 
\label{fig:ising} }
\end{figure}

This setup exhibits an ensemble MPE [Fig.~\ref{fig:ising}(a)], whose microscopic mechanism can be analyzed with our framework. Figure~\ref{fig:ising}(b) shows $c_{t}(\bm{x},\bm{y})$ at $t = 0.1$, when the ensemble MPE is present, for the state pairs with $\epsilon(\bm{x}) \geq \epsilon(\bm{y})$. From the figure, we can identify five groups of states with particularly large microstate MPEs, highlighted by blue symbols on the axes. \begin{green}First, when $\bm{x}$ is one of $(\uspin\dspin\uspin\dspin\uspin\dspin)$, $(\uspin\dspin\uspin\dspin\dspin\dspin)$, $(\uspin\dspin\dspin\uspin\dspin\dspin)$, or their cyclic permutations,\end{green} $c_{t}(\bm{x},\bm{y})$ becomes negative for almost all states $\bm{y}$ with $\epsilon(\bm{x}) \geq \epsilon(\bm{y})$, which means $\bm{x}$ tends to be relatively unstable. These states $\bm{x}$ have multiple isolated upspins, which give high energy due to the coupling term $-6\sum_{i}x_{i}x_{i+1}$, but they can relax quickly because flipping an isolated upspin results in a large energy decrease $\Delta\epsilon = -27$. \begin{green}Second, when $\bm{y}$ is one of $(\uspin\uspin\uspin\dspin\dspin\dspin)$, $(\uspin\uspin\uspin\uspin\dspin\dspin)$, or their cyclic permutations,\end{green} $c_{t}(\bm{x},\bm{y})$ tends to be negative for many other states $\bm{x}$ with $\epsilon(\bm{x}) \geq \epsilon(\bm{y})$, meaning that $\bm{y}$ tends to be relatively metastable. These states $\bm{y}$ have a large domain of connected upspins and therefore have relatively low energy, but they relax slowly because flipping an upspin at the edge of a connected upspin domain produces only a small energy drop $\Delta\epsilon = -3$. Together, these states with isolated upspins or connected upspin domains give rise to microstate MPEs. After averaging over $\piT T(\bm{x})\piT T(\bm{y})$, these negative $c_{t}(\bm{x},\bm{y})$ collectively produce $C_{t}(T) < 0$ over a wide range of $T$, which is equivalent to the existence of the ensemble MPE for a broad range of initial temperatures [Fig.~\ref{fig:ising}(c)]. 
\begin{green}We have fixed $\T B$ and the system parameters in the figure, but this mechanism is expected to persist as long as there is a sufficient contrast between the fast and slow flip rates mentioned above.\end{green}

\begin{green}This example again highlights the distinction between the relative metastability in the sense of microstate MPE and the metastability of energy landscapes. In this system, states such as $(\uspin\uspin\uspin\dspin\dspin\dspin)$ and $(\uspin\uspin\uspin\uspin\dspin\dspin)$ are relatively metastable in the sense of microstate MPE, but they are not in a metastable region. In fact, the system can relax from these states through a sequence of transitions, $(\uspin\uspin\uspin\uspin\dspin\dspin)\,\mathord{ \to }\,(\uspin\uspin\uspin\dspin\dspin\dspin)\,\mathord{ \to }\,(\uspin\uspin\dspin\dspin\dspin\dspin)\,\mathord{ \to }\,(\uspin\dspin\dspin\dspin\dspin\dspin)\,\mathord{ \to }\,(\dspin\dspin\dspin\dspin\dspin\dspin)$, along which the energy decreases monotonically. The metastability of these states is purely dynamical, i.e., due to the low rates of these transitions. In this way, the metastability-based explanation of the ensemble MPE in the ferromagnetic Ising model is made possible by our concept of relative metastability.\end{green}

\paragraph{Discussion}

In this Letter, we have introduced the microstate MPE based on microstate comparisons and shown that the ensemble MPE is microscopically characterized by an accumulation of the microstate MPE\@. \begin{green}The microstate MPE is interpreted as a ``relative metastability,'' a refined concept of metastability that generalizes metastability in the energy landscape. We successfully explained the ensemble MPEs of particle and spin systems within this universal framework.


Our results apply to general choices of initial distributions, monitored quantities, and time evolutions (see End Matter), offering a valuable tool for future study in a broader range of experimental and numerical setups.
As our detailed case studies have focused on equilibrium settings, a particularly important next step is to apply our framework to nonequilibrium settings. Overall, we expect that our results will help understand and harness a variety of MPEs in a unified manner.\end{green}

\vspace{\sectionsep} 
\begin{acknowledgments}
The authors thank Amit Kumar Chatterjee for stimulating discussion to initiate this project. N.O. and S.I. thank Tan Van Vu for sharing his preliminary manuscript coauthored with H. Hayakawa. N.O. thanks Hosho Katsura, Ryuna Nagayama, Ken Hiura, and Kohei Yoshimura for discussions. N.O. is supported by JSPS KAKENHI Grant No.\ 23KJ0732 and No.\ 26KJ0175. H.H. is supported by the Kyoto University Foundation. S.I. is supported by JSPS KAKENHI Grants No.\ 21H01560, No.\ 22H01141, No.\ 23H00467, and No.\ 24H00834, JST ERATO Grant No.\ JPMJER2302, and the UTEC-UTokyo FSI Research Grant Program.

\begin{green}
\paragraph{Note}
\textit{The previous version of this Letter on arXiv~\cite{Ohga2024MicroscopicTheory} included a separate result that rigorously proved the absence of the MPE in certain systems. Although this result remains valid, we removed it in the revision and reframed the entire Letter to provide a more coherent presentation.}
\end{green}

\end{acknowledgments}

\protected\def\arXivFixSpace{\futurelet\arXivFixSpaceNext\arXivFixSpaceI}\def\arXivFixSpaceI{\expandafter\ifx\csname\space\endcsname\arXivFixSpaceNext\expandafter\arXivFixSpaceGobble\fi}\def\arXivFixSpaceGobble#1{}

\onecolumngrid 

\clearpage

\begin{center} 

\textbf{\large End Matter}

\end{center}

\vspace*{1.5em} 
\twocolumngrid

\begin{green}
\paragraph{Main result for general definitions of the ensemble MPE}

We present our main result for general initial distributions and a broad class of monitored quantities. Consider a parameterized initial distribution $\rho_{\theta}(\bm{x})$ with a parameter $\theta$, and compare two initial values of $\theta$. In most cases, $\theta$ simply represents the initial temperature $T$. If another parameter, say the chemical potential $\mu$, is also changed between the two distributions, we could take a linear parameterization $T = \theta$ and $\mu = \mu_{0}+\zeta\theta$ with constants $\mu_{0}$ and $\zeta$. The distribution $\rho_{\theta}(\bm{x})$ is often a Gibbs distribution, but it could be an arbitrary equilibrium or nonequilibrium distribution, as long as $\rho_{\theta}(\bm{x})$ is strictly positive on $\mathcal{X}$ and continuously differentiable in $\theta$. We write the time evolution of the probability distribution with the initial parameter $\theta$ as $p_{t}^{\theta}(\bm{x}) \coloneqq \intX y\, P_{t}(\bm{x}\vert\bm{y})\rho_{\theta}(\bm{y})$.

We introduce a general form of a monitored quantity,
\begin{equation}
\Psi_{t}(\theta) \coloneqq \intX x\:\psi\bm{(}p_{t}^{\theta}(\bm{x});\bm{x}\bm{)},
\label{EM/eq:general-quantity}
\end{equation}
where $\psi$ is a function from $\mathbb{R}_{> 0}\times\mathcal{X}$ to $\mathbb{R}$, so that $\psi\bm{(}p_{t}^{\theta}(\bm{x});\bm{x}\bm{)}$ depends on the state $\bm{x}$ and the probability $p_{t}^{\theta}(\bm{x})$. We assume that $\psi(\xi;\bm{x})$ is continuously differentiable in $\xi$. This form of monitored quantity encompasses a large fraction of choices in the literature, including the KL divergence~\cite{Lu2017NonequilibriumThermodynamics}, the general $f$-divergence~\cite{Van2025ThermomajorizationMpemba}, average energy~\cite{Biswas2020Mpemba,Biswas2022MpembaEffect,BaityJesi2019MpembaEffect,Vadakkayil2021ShouldAHotterParamagnet,Chatterjee2024Multiple,Das2023PerspectivesOnAFewPuzzles,Chatterjee2024MpembaEffect}, and the average of macroscopic observables~\cite{Pemartin2024ShortcutsOf,Pomares2026UnravelingAnomalous,Yaacoby2026UnderstandingTheMpemba}.

We define the ensemble MPE by considering two initial parameters $\theta = \Th L,\Th H$ and observing a crossing of $\Psi_{t}(\Th L)$ and $\Psi_{t}(\Th H)$. At the initial time, we assume that $\Psi_{0}(\theta) = \intX x\,\psi\bm{(}\rho_{\theta}(\bm{x});\bm{x}\bm{)}$ is monotonically increasing in $\theta$ over a range of interest $\theta \in [\theta_{1},\theta_{2}]$. Then, we say that the ensemble MPE is present at time $t$ between $\Th L$ and $\Th H$ ($\theta_{1} \leq \Th L < \Th H \leq \theta_{2}$) if 
\begin{equation}
\Psi_{t}(\Th L) > \Psi_{t}(\Th H).
\label{EM/eq:ensemble_def}
\end{equation}
This formulation substantially generalizes Eq.~\eqref{eq:ensemble_def} in the main text.

We analyze this general ensemble MPE in terms of a general form of microstate MPE\@. We introduce two auxiliary potentials (functions of states),
\begin{equation}
u_{\theta}(\bm{x}) \coloneqq \frac{\partial\ln\rho_{\theta}(\bm{x})}{\partial\theta},\quad v_{t}^{\theta}(\bm{x}) \coloneqq \frac{\partial\psi(\xi;\bm{x})}{\partial\xi}\biggr\vert_{\xi = p_{t}^{\theta}(\bm{x})},
\label{EM/eq:potential_def}
\end{equation}
where $u_{\theta}(\bm{x})$ may depend on $\theta$, and $v_{t}^{\theta}(\bm{x})$ may depend on $\theta$ and $t$. We define the general microstate MPE between microstates $\bm{x}$ and $\bm{y}$ by the condition 
\begin{equation}
\tilde{c}_{t,\theta}(\bm{x},\bm{y}) \coloneqq \bigl[\bar{v}_{t}^{\theta}(\bm{x})-\bar{v}_{t}^{\theta}(\bm{y})\bigr][u_{\theta}(\bm{x})-u_{\theta}(\bm{y})] < 0,
\label{EM/eq:microstate_def}
\end{equation}
where we introduce the average with a fixed initial state $\bm{y}$ as $\bar{v}_{t}^{\theta}(\bm{y}) \coloneqq \intX x\,v_{t}^{\theta}(\bm{x})P_{t}(\bm{x}\vert\bm{y})$, which satisfies $\bar{v}_{0}^{\theta}(\bm{x}) = v_{0}^{\theta}(\bm{x})$ at time 0 but $\bar{v}_{t}^{\theta}(\bm{x}) \neq  v_{t}^{\theta}(\bm{x})$ for $t > 0$ in general. This definition compares two microstates $\bm{x}$ and $\bm{y}$ and says that a state with an initially higher $u_{\theta}$ yields a lower potential ${v}_{t}^{\theta}$ on average after time evolution.

With this definition, the result in the main text extends as follows. For a fixed time $t$ and a parameter window $[\theta_{1},\theta_{2}]$, the following two statements are equivalent: \textit{(a) The ensemble MPE [Eq.~\eqref{EM/eq:ensemble_def}] is present at time $t$ for at least one pair of initial parameters $\Th L,\Th H \in [\theta_{1},\theta_{2}]$; (b) The average of $\tilde{c}_{t,\theta}(\bm{x},\bm{y})$,}
\begin{equation}
\tilde{C}_{t}(\theta) \coloneqq \intXX xy\,\tilde{c}_{t,\theta}(\bm{x},\bm{y})\rho_{\theta}(\bm{x})\rho_{\theta}(\bm{y}),
\label{EM/eq:main-result}
\end{equation}
\textit{is negative for at least one parameter value $\theta \in (\theta_{1},\theta_{2})$.}
Statement (b) means that negative $\tilde{c}_{t,\theta}(\bm{x},\bm{y})$ dominates the average, and the microstate MPE is prevalent in this sense. This result is proved by showing $\tilde{C}_{t}(\theta) = 2\partial\Psi_{t}(\theta)/\partial\theta$ and relating $\partial\Psi_{t}(\theta)/\partial\theta < 0$ to the ensemble MPE (see the SM~\cite{SM} for details). 

This generalized microstate MPE is certainly more complicated than the specific case in the main text. It involves two potentials, $u_{\theta}(\bm{x})$ and $v_{t}^{\theta}(\bm{x})$, instead of the one potential $\epsilon(\bm{x})$. If the two potentials were totally unrelated, the microstate MPE $\tilde{c}_{t,\theta}(\bm{x},\bm{y}) < 0$ would lack a clear physical interpretation. Fortunately, the two potentials are often closely related in physically relevant situations. For example, $u_{\theta}(\bm{x})$ is often a monotonically increasing function of $v_{0}^{\theta}(\bm{x})$. In this case, having an initially higher $u_{\theta}(\bm{x})$ is equivalent to having an initially higher $v_{0}^{\theta}(\bm{x})$. Thus, the microstate MPE $\tilde{c}_{t,\theta}(\bm{x},\bm{y}) < 0$ is depicted by the crossing of the two curves $\bar{v}_{s}^{\theta}(\bm{x})$ and $\bar{v}_{s}^{\theta}(\bm{y})$ over $0 \leq  s \leq  t$, similarly to Fig.~\ref{fig:concept}(b). Even if this is not the case, it is always guaranteed that $\tilde{C}_{0}(\theta)\geq0$, i.e., the average of 
\begin{equation}
\tilde{c}_{0,\theta}(\bm{x},\bm{y}) = \bigl[v_{0}^{\theta}(\bm{x})-v_{0}^{\theta}(\bm{y})\bigr][u_{\theta}(\bm{x})-u_{\theta}(\bm{y})]
\label{EM/eq:microstate_init}
\end{equation}
over $\rho_{\theta}(\bm{x})\rho_{\theta}(\bm{y})$ is nonnegative, which follows from $\tilde{C}_{0}(\theta) = 2\partial\Psi_{0}(\theta)/\partial\theta$ and the fact that $\Psi_{0}(\theta)$ is increasing in $\theta$. This fact generally suggests the tendency that $u_{\theta}(\bm{x})-u_{\theta}(\bm{y})$ and $v_{0}^{\theta}(\bm{x})-v_{0}^{\theta}(\bm{y})$ have the same sign, and consequently, a higher $u_{\theta}(\bm{x})$ tends to be associated with a higher $v_{0}^{\theta}(\bm{x})$.

This generalized main result has both conceptual and practical implications, in parallel with the discussion in the main text. Conceptually, this result says that the microstate MPE involving the two potentials $u_{\theta}(\bm{x})$ and $v_{t}^{\theta}(\bm{x})$ can be regarded as the universal microscopic behavior underlying the ensemble MPE in terms of $\rho_{\theta}$ and $\Psi_{t}(\theta)$. Practically, this result allows us to interpret a state pair $(\bm{x},\bm{y})$ with a large negative value of $\tilde{c}_{t,\theta}(\bm{x},\bm{y}) \rho_\theta(\bm x) \rho_\theta (\bm y)$ as a central contribution to the ensemble MPE, thereby providing a tool for analyzing simulations and experiments.

In addition, our framework can be used to assess whether a chosen pair of an initial distribution $\rho_{\theta}$ and a monitored quantity $\Psi_{t}$ is physically compatible. In our framework, the potential $u_{\theta}(\bm{x})$ is determined by the initial distribution, and the functional form of $v_{t}^{\theta}(\bm{x})$ is determined by the monitored quantity. As discussed above, if a high value of $u_{\theta}(\bm{x})$ tends to imply a high value of $v_{0}^{\theta}(\bm{x})$, the microstate MPE is physically interpretable as a crossing of $\bar{v}_{t}^{\theta}(\bm{x})$ and $\bar{v}_{t}^{\theta}(\bm{y})$, which could represent a counterintuitive, nontrivial relaxation phenomenon. Therefore, this tendency of $u_{\theta}(\bm{x})$ and $v_{0}^{\theta}(\bm{x})$ can be considered as a signature that the choices of $\rho_{\theta}$ and $\Psi_{t}$ are consistent.

\paragraph{Applications to specific definitions of ensemble MPE}

We specialize this general framework to three specific definitions of ensemble MPEs in the literature. First, we confirm that the general framework reduces to the specific case in the main text by choosing Gibbs initial distributions and monitoring the average energy. More precisely, we choose $\theta = T$, $\rho_{\theta}(\bm{x}) = \piT{T}(\bm{x})$, and $\psi(\xi;\bm{x}) = \epsilon(\bm{x})\xi$ so that $\Psi_t(\theta) = E_t(T)$. By Eq.~\eqref{EM/eq:potential_def}, the potential functions read $u_{\theta}(\bm{x}) = (\kB T^2)^{-1}[\epsilon(\bm{x})-\langle\epsilon\rangle_{T}]$ and $v_{t}^{\theta}(\bm{x}) = \epsilon(\bm{x})$ (we use $\theta$ and $T$ interchangeably for the first two examples). Thus, the measure of the microstate MPE $\tilde{c}_{t,\theta}(\bm{x},\bm{y})$ is given by $\tilde{c}_{t,\theta}(\bm{x},\bm{y}) = (\kB T^2)^{-1}c_{t}(\bm{x},\bm{y})$ with $c_{t}(\bm{x},\bm{y})$ in Eq.~\eqref{eq:microstate_def} of the main text. In this way, $\tilde{c}_{t,\theta}(\bm{x},\bm{y})$ reproduces $c_{t}(\bm{x},\bm{y})$ up to a prefactor $(\kB T^2)^{-1}$, which is independent of microstates and does not affect the theory. 

As the second example, we monitor the KL divergence in the equilibrium setup, i.e., both the initial and final distributions are Gibbs distributions. Assuming that the final distribution is the Gibbs distribution with bath temperature $\T B$, the KL divergence reads $D_{t}(T) \coloneqq \intX x\,p_{t}^{T}(\bm{x})\ln[p_{t}^{T}(\bm{x})/\piT{\T B}(\bm{x})]$ for an initial temperature $T$. We must restrict the initial temperature to $T > \T B$ to ensure that $D_{0}(T)$ is monotonically increasing in $T$~\cite{Lu2017NonequilibriumThermodynamics}. The ensemble MPE is defined by
\begin{equation}
D_{t}(\T H) < D_{t}(\T L)
\label{EM/eq:ensemble_KL_def}
\end{equation}
with $\T H > \T L > \T B$. This definition is presumably the most widely used in the literature due to its favorable properties, such as the nonnegativity and monotonicity under Markovian evolution~\cite{Lu2017NonequilibriumThermodynamics}. It corresponds to choosing $\theta = T$, $\rho_{\theta}(\bm{x}) = \piT{T}(\bm{x})$, and $\psi(\xi;\bm{x}) = \xi\ln[\xi/\piT{\T B}(\bm{x})]$. The potentials are given by $u_{\theta}(\bm{x}) = (\kB T^2)^{-1}[\epsilon(\bm{x})-\langle\epsilon\rangle_{T}]$ and $v_{t}^{\theta}(\bm{x}) = \ln[p_{t}^{T}(\bm{x})/\piT{\T B}(\bm{x})]+1$. 

We can interpret these potentials in terms of stochastic thermodynamics. In stochastic thermodynamics, each microstate is associated with the stochastic entropy $s_{t}^{T}(\bm{x}) \coloneqq -\kB\ln p_{t}^{T}(\bm{x})$ and nonequilibrium free energy $f_{t}^{T}(\bm{x}) \coloneqq \epsilon(\bm{x})-\T Bs_{t}^{T}(\bm{x})$, and $f_{t}^{T}(\bm{x})$ determines the total stochastic entropy production from state $\bm{x}$ at time $t$ until the final equilibrium (see Eqs.~(76)--(78) of Ref.~\cite{VandenBroeck2015EnsembleAndTrajectory}). At the initial time, the nonequilibrium free energy is given by $f_{0}^{T}(\bm{x}) = (1-\T B/T)\epsilon(\bm{x})+(\T B/T)F_{T}$, where we use $p_{0}^{T}(\bm{x}) = \piT T(\bm{x})$. We can rewrite the two potentials as $u_{\theta}(\bm{x}) = (\kB T^2)^{-1}(1-\T B/T)^{-1}f_{0}^{T}(\bm{x})+\mathrm{const}.$\ and $v_{t}^{\theta}(\bm{x}) = (\kB\T B)^{-1}f_{t}^{T}(\bm{x})+\mathrm{const}.$, with the constants independent of $\bm{x}$. Thus, the measure of microstate MPE $\tilde{c}_{t,\theta}(\bm{x},\bm{y})$ reads
\begin{align}
\tilde{c}_{t,\theta}(\bm{x},\bm{y}) &  = (\kB T^2)^{-1}(\kB\T B)^{-1}(1-\T B/T)^{-1}
\nonumber \\
 & \quad\times\bigl[\bar{f}_{t}^{T}(\bm{x})-\bar{f}_{t}^{T}(\bm{y})\bigr]\bigl[f_{0}^{T}(\bm{x})-f_{0}^{T}(\bm{y})\bigr],
\label{EM/eq:microstate_KL}
\end{align}
with $\theta = T$, where we define $\bar{f}_{t}^{T}(\bm{y}) = \intX x\,f_{t}^{T}(\bm{x})P_{t}(\bm{x}\vert\bm{y})$ as above. Noting that $(1-\T B/T)^{-1} > 0$, the microstate MPE is characterized by a crossing of the nonequilibrium free energies $\bar{f}_{t}^{T}(\bm{x})$ and $\bar{f}_{t}^{T}(\bm{y})$, i.e., a microstate with initially higher nonequilibrium free energy having a lower nonequilibrium free energy at later times. As in the main text, this microstate MPE is further interpreted as relative metastability of the nonequilibrium free energy. Taken together, we conclude that the ensemble MPE in terms of the KL divergence is microscopically characterized by the relative metastability of microstates in terms of $f_{t}^{T}(\bm{x})$. We numerically demonstrate these ensemble and microstate MPEs in the SM~\cite{SM} using the same example systems as in the main text.

As our third example, we take the so-called inverse MPE~\cite{Lu2017NonequilibriumThermodynamics,Israel2019PRX}\@. We consider the same setup as in the second example, but we focus on $T < \T B$, over which $D_{0}(T)$ is monotonically \textit{decreasing} in $T$. The ensemble MPE is defined by $D_{t}(\T H) > D_{t}(\T L)$ with $\T B > \T H > \T L$. We take a reversed parameterization $\theta = \T B-T$, $\rho_{\theta}(\bm{x}) = \piT{\T B-\theta}(\bm{x})$, and $\psi(\xi;\bm{x}) = \xi\ln[\xi/\piT{\T B}(\bm{x})]$ to ensure that $\Psi_{0}(\theta)$ is monotonically \textit{increasing} in $\theta$. By a calculation similar to that above, we obtain
\begin{align}
\tilde{c}_{t,\theta}(\bm{x},\bm{y}) &  = -(\kB T^2)^{-1}(\kB\T B)^{-1}(1-\T B/T)^{-1}
\nonumber \\
 & \quad\times\bigl[\bar{f}_{t}^{T}(\bm{x})-\bar{f}_{t}^{T}(\bm{y})\bigr]\bigl[f_{0}^{T}(\bm{x})-f_{0}^{T}(\bm{y})\bigr],
\label{EM/eq:microstate_KLinv}
\end{align}
where $T$ on the right-hand side is shorthand for $\T B-\theta$. Noting $-(1-\T B/T)^{-1} > 0$, this microstate MPE is interpreted exactly in the same way as Eq.~\eqref{EM/eq:microstate_KL}. Therefore, the inverse MPE with the KL divergence is also understood from the crossings of $\bar{f}_{t}^{T}(\bm{x})$ and $\bar{f}_{t}^{T}(\bm{y})$, i.e., a relative metastability in terms of $f_{t}^{T}(\bm{x})$. 

We have so far restricted ourselves to equilibrium initial distributions, but our formulation is also applicable to a nonequilibrium initial $\rho_{\theta}$, for example in Refs.~\cite{BaityJesi2019MpembaEffect,Schwarzendahl2022AnomalousCooling,Biswas2024MpembaEffect,Chatterjee2023QuantumMpemba,Carollo2021ExponentiallyAccelerated,Nava2025PontusMpemba}. The associated potential $u_{\theta}(\bm{x})$ is no longer proportional to the energy $\epsilon(\bm{x})$, and it reflects the details of the nonequilibrium driving. For example, when the degree of nonequilibrium is small, and $\rho_{\theta}$ is a perturbed Gibbs distribution, then $u_{\theta}(\bm{x})$ would be interpreted as the energy landscape with a small nonequilibrium correction. It is an interesting future direction to analyze and understand ensemble MPEs from nonequilibrium initial distributions by the interplay between the two potentials $u_{\theta}$ and $v_{t}^{\theta}$.
\end{green}

\onecolumngrid

\appendix
\medskip{}

\appendix 
\counterwithout{equation}{section} 

\clearpage 

\onecolumngrid 

\setcounter{equation}{0} 
\setcounter{figure}{0} 
\setcounter{table}{0} 
\setcounter{page}{1} 

\renewcommand{\theequation}{S\arabic{equation}} 
\renewcommand{\thefigure}{S\arabic{figure}} 
\renewcommand{\thesection}{\Alph{section}} 
\renewcommand{\thesubsection}{\arabic{subsection}} 

\let\oldsection\section 
\let\oldsubsection\subsection 
\let\olduppercase\uppercase 
\renewcommand{\section}[1]{%
   \refstepcounter{section} 
   \oldsection{\thesection.~~~#1} 
} 
\renewcommand{\subsection}[1]{%
   \refstepcounter{subsection} 
   \oldsubsection{\thesection.\thesubsection~~~#1} 
}

\begin{center} 
\textbf{\large Supplemental Material for\\[0.1em] \MyTitle}

\vspace*{1em}
Naruo\hspace{0.35em}Ohga,\hspace{0.35em}Hisao\hspace{0.35em}Hayakawa,\hspace{0.35em}and\hspace{0.35em}Sosuke\hspace{0.35em}Ito 

\vspace*{1.5em} 
\end{center}

This Supplemental Material is organized as follows. We prove the main result in the main text (specific to the definition of ensemble MPE with $\piT T$ and $E_{t}(T)$) in Sec.~\ref{sec:result1}\@. We prove the generalized result in the End Matter (for the general definition with $\rho_{\theta}$ and $\Psi_{t}(\theta)$) in Sec.~\ref{sec:result-gen}\@. The latter proof includes the former as a special case, and Sec.~\ref{sec:result1} is not needed for logical completeness. Nevertheless, the special case is worth presenting separately. In Sec.~\ref{sec:eigenmode}, we relate the main result to the eigenmode analysis of Markovian systems. Section~\ref{sec:large-system} presents numerical results for a larger Ising model, extending the small Ising example in the main text, to show that our result remains valid for large systems. Section~\ref{sec:example-KL} numerically demonstrates the generalized main result in the End Matter, using the ensemble MPE with the KL divergence and the associated microstate MPE\@. 

\vspace*{1.5em}
\twocolumngrid

\section{Proof of the main result in the main text 
\label{sec:result1}}

We prove the main result. As briefly described in the main text, the proof proceeds in two steps, one relating $\partial E_{t}(T)/\partial T$ with $C_{t}(T)$ and the other relating the ensemble MPE with $\partial E_{t}(T)/\partial T < 0$.

\paragraph{First step}

We relate $C_{t}(T)$ with $\partial E_{t}(T)/\partial T$ by calculating the derivative of $E_{t}(T)$. We first calculate the derivative of the initial Gibbs distribution: 
\begin{align}
\frac{\partial\piT T(\bm{y})}{\partial T} &  = \piT T(\bm{y})\frac{\partial}{\partial T}\ln\piT T(\bm{y})
\nonumber \\
 &  = \piT T(\bm{y})\left[\frac{\epsilon(\bm{y})}{\kB T^{2}}-\frac{\intX x\,e^{-\epsilon(\bm{x})/\kB T}\epsilon(\bm{x})/\kB T^{2}}{\intX x\,e^{-\epsilon(\bm{x})/\kB T}}\right]
\nonumber \\
 &  = \frac{1}{\kB T^{2}}\piT T(\bm{y})\left[\epsilon(\bm{y})-\langle\epsilon\rangle_{T}\right],
\label{SM/eq:Gibbs_deriv}
\end{align}
where we introduce $\langle\epsilon\rangle_{T} \coloneqq \intX x\,\epsilon(\bm{x})\piT T(\bm{x})$. Using this expression, the derivative of $E_{t}(T)$ is given by 
\begin{align}
\frac{\partial E_{t}(T)}{\partial T} &  = \frac{\partial}{\partial T}\intX y\,\bar{\epsilon}_t(\bm{y})\piT T(\bm{y})
\nonumber \\
 &  = \frac{1}{\kB T^{2}}\intX y\,\bar{\epsilon}_t(\bm{y})\left[\epsilon(\bm{y})-\langle\epsilon\rangle_{T}\right]\piT T(\bm{y}).
\label{SM/eq:FDR}
\end{align}
The last expression of Eq.~\eqref{SM/eq:FDR} is proportional to the covariance between the energy at time $0$ and the average energy at time $t$, and thus Eq.~\eqref{SM/eq:FDR} is essentially the fluctuation--dissipation theorem. We rearrange Eq.~\eqref{SM/eq:FDR} to obtain
\begin{align}
 & 2\kB T^{2}\frac{\partial E_{t}(T)}{\partial T}
\nonumber \\
 &  = 2\intXX xy\,\bar{\epsilon}_t(\bm{y})[\epsilon(\bm{y})-\epsilon(\bm{x})]\piT T(\bm{x})\piT T(\bm{y})
\nonumber \\
 &  = \intXX xy\,\bigl[\bar{\epsilon}_t(\bm{y})-\bar{\epsilon}_t(\bm{x})\bigr][\epsilon(\bm{y})-\epsilon(\bm{x})]\piT T(\bm{x})\piT T(\bm{y}),
\label{SM/eq:FDR_rearrange}
\end{align}
where the first equality uses $\intX x\,\piT T(\bm{x}) = 1$, and the second equality follows from the exchange of variables $\bm{x}$ and $\bm{y}$. Comparing the last expression with the definitions of $C_{t}(T)$ and $c_{t}(\bm{x},\bm{y})$ gives
\begin{equation}
C_{t}(T) = 2\kB T^{2}\frac{\partial E_{t}(T)}{\partial T}.
\label{SM/eq:FDR_final}
\end{equation}
Since the coefficient $2\kB T^{2}$ is positive, $C_{t}(T) < 0$ is equivalent to $\partial E_{t}(T)/\partial T < 0$.

\paragraph{Second step}

We prove the equivalence between the two statements of the main result. We note that the average energy $E_{t}(T)$ is continuously differentiable in $T$, since the right-hand side of Eq.~\eqref{SM/eq:FDR} is continuous in $T$.

Suppose that statement (a) holds, i.e., the ensemble MPE $E_{t}(\T L) > E_{t}(\T H)$ is present for a pair of temperatures $\T L,\T H$ with $T_{1} \leq \T L < \T H \leq  T_{2}$. Then, the mean-value theorem implies that there exists a temperature $T$ such that $\T L < T < \T H$ and $\partial E_{t}(T)/\partial T < 0$. This $T$ satisfies $T_{1} < T < T_{2}$. Thus, statement (b) of the main result is satisfied.

Conversely, suppose that statement (b) is satisfied, i.e., $\partial E_{t}(T)/\partial T < 0$ for a temperature $T$ with $T_{1} < T < T_{2}$. Since $\partial E_{t}(T)/\partial T$ is continuous in $T$, we can take $\T L$ and $\T H$ such that $T_{1} < \T L < T < \T H < T_{2}$ and $\partial E_{t}(T)/\partial T < 0$ for all $T \in [\T L,\T H]$. Over the interval $T \in [\T L,\T H]$, $E_{t}(T)$ is monotonically decreasing in $T$. This implies $E_{t}(\T L) > E_{t}(\T H)$, i.e., statement (a) holds.

\begin{green}
\section{Proof of the generalized result in the End Matter
\label{sec:result-gen}}

We prove the extension of the main result for the general definition of ensemble MPE presented in the End Matter. The proof is parallel to Sec.~\ref{sec:result1}, again consisting of two steps.

\paragraph{First step}

We relate $\tilde{C}_{t}(\theta)$ with $\partial\Psi_{t}(\theta)/\partial\theta$. Using the assumption that $\psi(\xi;\bm{x})$ is continuously differentiable in $\xi$, and $\rho_{\theta}(\bm{y})$ is continuously differentiable in $\theta$, the derivative of $\Psi_{t}(\theta)$ is evaluated as
\begin{align}
\frac{\partial}{\partial\theta}\Psi_{t}(\theta) &  = \intX x\,\frac{\partial}{\partial\theta}\psi\bm{(}p_{t}^{\theta}(\bm{x});\bm{x}\bm{)}
\nonumber \\
 &  = \intX x\,\frac{\partial p_{t}^{\theta}(\bm{x})}{\partial\theta}\frac{\partial\psi(\xi;\bm{x})}{\partial\xi}\biggr\vert_{\xi = p_{t}^{\theta}(\bm{x})}
\nonumber \\
 &  = \intXX xy\,P_{t}(\bm{x}\vert\bm{y})\frac{\partial\rho_{\theta}(\bm{y})}{\partial\theta}\frac{\partial\psi(\xi;\bm{x})}{\partial\xi}\biggr\vert_{\xi = p_{t}^{\theta}(\bm{x})}.
\label{SM/eq:gen_derivative}
\end{align}
By inserting the definitions of the two potentials in Eq.~\eqref{EM/eq:potential_def}, we obtain 
\begin{align}
\frac{\partial}{\partial\theta}\Psi_{t}(\theta) &  = \intXX xy\,P_{t}(\bm{x}\vert\bm{y})\rho_{\theta}(\bm{y})u_{\theta}(\bm{y})v_{t}^{\theta}(\bm{x})
\nonumber \\
 &  = \intX y\,\rho_{\theta}(\bm{y})u_{\theta}(\bm{y})\bar{v}_{t}^{\theta}(\bm{y}).
\label{SM/eq:gen_derivative_pot}
\end{align}
Noting the relation 
\begin{align}
\langle u\rangle_{\theta}\, & \! \coloneqq \intX x\,u_{\theta}(\bm{x})\rho_{\theta}(\bm{x})
\nonumber \\
 &  = \frac{\partial}{\partial\theta}\intX x\,\rho_{\theta}(\bm{x}) = \frac{\partial}{\partial\theta}(1) = 0,
\end{align}
we can rearrange Eq.~\eqref{SM/eq:gen_derivative_pot} in a similar manner to Eq.~\eqref{SM/eq:FDR_rearrange} as follows:
\begin{align}
 & 2\frac{\partial}{\partial\theta}\Psi_{t}(\theta)
\nonumber \\
 &  = 2\intX y\,\bar{v}_{t}^{\theta}(\bm{y})[u_{\theta}(\bm{y})-\langle u\rangle_{\theta}]\rho_{\theta}(\bm{y})
\nonumber \\
 &  = 2\intXX xy\,\bar{v}_{t}^{\theta}(\bm{y})[u_{\theta}(\bm{y})-u_{\theta}(\bm{x})]\rho_{\theta}(\bm{x})\rho_{\theta}(\bm{y})
\nonumber \\
 &  = \intXX xy\,\bigl[\bar{v}_{t}^{\theta}(\bm{y})-\bar{v}_{t}^{\theta}(\bm{x})\bigr][u_{\theta}(\bm{y})-u_{\theta}(\bm{x})]\rho_{\theta}(\bm{x})\rho_{\theta}(\bm{y}).
\end{align}
Comparing with the definitions of $\tilde{C}_{t}(\theta)$ and $\tilde{c}_{t,\theta}(\bm{x},\bm{y})$, we obtain
\begin{equation}
\tilde{C}_{t}(\theta) = 2\frac{\partial\Psi_{t}(\theta)}{\partial\theta}.
\label{SM/eq:gen_FDR_final}
\end{equation}
This relation shows that $\tilde{C}_{t}(\theta) < 0$ is equivalent to $\partial\Psi_{t}(\theta)/\partial\theta < 0$.

\paragraph{Second step}

We prove the equivalence between statements (a) and (b) of the generalized result. We first confirm that $\partial\Psi_{t}(\theta)/\partial\theta$ is continuous in $\theta$. This follows from Eq.~\eqref{SM/eq:gen_derivative} and the continuity of $\partial\rho_{\theta}(\bm{y})/\partial\theta$ in $\theta$, of $p_{t}^{\theta}(\bm{x}) = \intX y\,P_{t}(\bm{x}\vert\bm{y})\rho_{\theta}(\bm{y})$ in $\theta$, and of $\partial\psi(\xi;\bm{x})/\partial\xi$ in $\xi$.

Suppose that statement (a) holds, i.e., the ensemble MPE $\Psi_{t}(\Th L) > \Psi_{t}(\Th H)$ is present for a pair of parameter values $\Th L,\Th H$ with $\theta_{1} \leq \Th L < \Th H \leq \theta_{2}$. Then, by the mean-value theorem, there exists a parameter value $\theta$ such that $\Th L < \theta < \Th H$ and $\partial\Psi_{t}(\theta)/\partial\theta < 0$. This implies statement (b).

Conversely, suppose that statement (b) is satisfied, i.e., $\partial\Psi_{t}(\theta)/\partial\theta < 0$ holds for a parameter value $\theta$ with $\theta_{1} < \theta < \theta_{2}$. Since $\partial\Psi_{t}(\theta)/\partial\theta$ is continuous in $\theta$, we can take $\Th L$ and $\Th H$ such that $\theta_{1} < \Th L < \theta < \Th H < \theta_{2}$ and $\partial\Psi_{t}(\theta)/\partial\theta < 0$ for all $\theta \in [\Th L,\Th H]$. Over the interval $\theta \in [\Th L,\Th H]$, $\Psi_{t}(\theta)$ is monotonically decreasing in $\theta$. Therefore, $\Psi_{t}(\Th L) > \Psi_{t}(\Th H)$ holds, i.e., the ensemble MPE is present.
\end{green}

\section{Relation to Markovian eigenmode analysis 
\label{sec:eigenmode}}

\subsection{Eigenmodes of Markovian time evolution}

In this section, we focus on Markovian systems and relate our main result to the eigenmode analysis of the Markovian generator of time evolution. Let $\mathcal{L}$ denote the generator of the Markovian time evolution of the probability distribution. Mathematically, the generator is a linear map from a function on $\mathcal{X}$ to another function on $\mathcal{X}$. For example, $\mathcal{L}$ may be a Fokker--Planck operator for continuous systems, and it is the generator of a continuous-time Markov chain for discrete-state systems.
We define the adjoint operator $\mathcal{L}^{\dagger}$ through the identity $\intX x\,a(\bm{x})\mathcal{L}b(\bm{x}) = \intX x\,b(\bm{x})\mathcal{L}^{\dagger}a(\bm{x})$ for arbitrary real-valued functions $a(\bm{x})$ and $b(\bm{x})$ in an appropriate function space on~$\mathcal{X}$. For concreteness, we assume $\lim_{t \to \infty}P_{t}(\bm{x}\vert\bm{y}) = \piT{\T B}(\bm{x})$ with a bath temperature $\T B$ for every $\bm{y}$.

We review the basic properties of the eigenvalues and eigenfunctions of $\mathcal{L}$ and $\mathcal{L}^{\dagger}$ (e.g., Chapter 6 of Ref.~\cite{Risken1989FokkerPlanck}). The eigenvalue equations for $\mathcal{L}$ and $\mathcal{L}^{\dagger}$ read 
\begin{equation}
\mathcal{L}\phi_{\alpha}(\bm{x}) = \lambda_{\alpha}\phi_{\alpha}(\bm{x}),\quad\mathcal{L}^{\dagger}\psi_{\alpha}(\bm{x}) = \lambda_{\alpha}\psi_{\alpha}(\bm{x}),
\end{equation}
where $\phi_{\alpha}(\bm{x})$ and $\psi_{\alpha}(\bm{x})$ are the eigenfunctions. We assume that the eigenvalues are discrete, labeled by $\alpha = 1,2,\dots$. The eigenfunctions can be taken to be biorthonormal, $\intX x\,\phi_{\alpha}(\bm{x})\psi_{\beta}(\bm{x}) = \delta_{\alpha\beta}$. For simplicity, we further assume that the sets of eigenfunctions $\{\phi_{\alpha}\}$ and $\{\psi_{\alpha}\}$ each form a complete basis of the function space on $\mathcal{X}$. Then, the conditional probability is expanded as 
\begin{equation}
P_{t}(\bm{x}\vert\bm{y}) = \sum_{\alpha\geq1}\exp(\lambda_{\alpha}t)\phi_{\alpha}(\bm{x})\psi_{\alpha}(\bm{y}).
\label{SM/eq:eig_expansion}
\end{equation}
\begin{green}Accordingly, the time evolution of the probability distribution $p_t^T(\bm x)=\intX{y}\,P_t(\bm x\vert\bm y)\piT{T}(\bm y)$ is expanded as
\begin{equation}
p^T_{t}(\bm{x}) = \sum_{\alpha\geq1}\exp(\lambda_{\alpha}t)\phi_{\alpha}(\bm{x})a_\alpha (T),
\label{SM/eq:eig_expansion_prob}
\end{equation}
where we introduce
\begin{equation}
a_\alpha(T)\coloneqq \intX{y}\,\psi_{\alpha}(\bm{y})\piT{T}(\bm y),
\label{SM/eq:eig_expansion_coeff}
\end{equation}
which is the coefficient on the $\alpha$th eigenfunction when we expand $\piT{T}(\Bullet)$ in terms of $\{\phi_{\alpha}(\Bullet)\}$.\end{green}

We further assume for simplicity that all the eigenvalues and eigenfunctions are real; this is true, for example, for overdamped systems satisfying detailed balance. We sort the eigenvalues as $\lambda_{1} \geq \lambda_{2} \geq \cdots$. It is known that the first eigenvalue and eigenfunctions satisfy $\lambda_{1} = 0$, $\phi_{1}(\bm{x}) = \piT{\T B}(\bm{x})$, and $\psi_{1}(\bm{x}) = 1$. Thus, all eigenvalues are nonpositive, and $\intX x\,\piT{\T B}(\bm{x})\psi_{\alpha}(\bm{x}) = \intX x\,\phi_{\alpha}(\bm{x}) = 0$ holds for all $\alpha\geq2$, as follows from the biorthonormality.

\subsection{Eigenmode analysis of ensemble MPEs}

Ensemble MPEs in Markovian systems have been commonly analyzed in terms of eigenmodes~\cite{Lu2017NonequilibriumThermodynamics,Israel2019PRX,Busiello2021InducingAndOptimizing,Gal2020Precooling,Cao2022FastFunctionalization,Chtrite2021TheMetastableMpemba,Walker2021AnomalousThermal,Walker2022MpembaEffect,Biswas2023MpembaEffect1,Biswas2023MpembaEffect2,Teza2023RelaxationShortcuts,Teza2023EigenvalueCrossing,Pemartin2024ShortcutsOf,Chatterjee2023QuantumMpemba,Chatterjee2024Multiple,Shapira2024Inverse,Ivander2023Hyperacceleration,Carollo2021ExponentiallyAccelerated,Kochsiek2022Accelerating,Wang2024MpembaEffects,Strachan2024NonMarkovianQuantum,Kumar2020ExponentiallyFaster,Kumar2022AnomalousHeating,Nava2024MpembaEffects,Chittari2023GeometricApproach,Moroder2024ThermodynamicsOfTheQuantum,Deguenther2022AnomalousRelaxation}. While the analysis is valid for any Markovian system, it becomes most relevant when a few modes are dominant in the time window of interest. As is common in the literature, we assume $0 = \lambda_{1} > \lambda_{2} > \lambda_{3}$ and consider a large enough $t$ so that $\exp(\lambda_{3}t),\exp(\lambda_{4}t),\ldots$ are exponentially smaller than $\exp(\lambda_{2}t)$. We can approximate Eqs.~\eqref{SM/eq:eig_expansion} and \eqref{SM/eq:eig_expansion_prob} as 
\begin{align}
P_{t}(\bm{x}\vert\bm{y}) &\simeq \piT{\T B}(\bm{x})+\exp(\lambda_{2}t)\phi_{2}(\bm{x})\psi_{2}(\bm{y}),
\label{SM/eq:eig_asymptotic} \\
p^T_{t}(\bm{x}) &\simeq \piT{\T B}(\bm{x})+\exp(\lambda_{2}t)a_{2}(T)\phi_{2}(\bm{x})
\label{SM/eq:eig_asymptotic_prob} 
\end{align}
in this asymptotic regime. Below, we focus on two definitions of the ensemble MPE for concreteness.

First, we consider the ensemble MPEs defined in terms of the KL divergence
[Eq.~\eqref{EM/eq:ensemble_KL_def}], which we discussed in the End Matter. Reference~\cite{Lu2017NonequilibriumThermodynamics} showed that this ensemble MPE is present in this asymptotic regime if
\begin{equation}
\bigl\vert a_{2}(\T H)\bigr\vert < \bigl\vert a_{2}(\T L)\bigr\vert,
\label{SM/eq:eig_condition_RuLaz}
\end{equation}
where $a_{2}(T)$ was defined in Eq.~\eqref{SM/eq:eig_expansion_coeff}.
Moreover, the condition in Eq.~\eqref{SM/eq:eig_condition_RuLaz} also applies to a broader range of definitions of ensemble MPEs~\cite{Lu2017NonequilibriumThermodynamics}.

In contrast, the condition in Eq.~\eqref{SM/eq:eig_condition_RuLaz} does not apply to the ensemble MPE in terms of the average energy in Eq.~\eqref{eq:ensemble_def}, which we used in the main text. In fact, this definition of ensemble MPEs is related to the eigenfunctions differently from Eq.~\eqref{SM/eq:eig_condition_RuLaz}. Using Eq.~\eqref{SM/eq:eig_asymptotic_prob}, we can expand the average energy in the asymptotic regime as 
\begin{equation}
E_{t}(T) \simeq \langle\epsilon\rangle_{\T B}+\exp(\lambda_{2}t)\epsilon_{2}a_{2}(T),
\label{SM/eq:eig_energy_asymptotic}
\end{equation}
where we define $\epsilon_{2} \coloneqq \intX x\,\epsilon(\bm{x})\phi_{2}(\bm{x})$, which is the expansion coefficient on the second eigenfunction when we expand $\epsilon(\Bullet)$ in terms of $\{\psi_{\alpha}(\Bullet)\}$. The difference of the average energies between two initial temperatures $T = \T H,\T L$ reads 
\begin{equation}
E_{t}(\T H)-E_{t}(\T L) \simeq \exp(\lambda_{2}t)\epsilon_{2}\left[a_{2}(\T H)-a_{2}(\T L)\right].
\end{equation}
Thus, the ensemble MPE of average energy is present in the asymptotic regime if the condition 
\begin{equation}
\epsilon_{2}a_{2}(\T H) < \epsilon_{2}a_{2}(\T L)
\label{SM/eq:eig_condition_energy}
\end{equation}
is satisfied.

The relation between the conditions \eqref{SM/eq:eig_condition_RuLaz} and \eqref{SM/eq:eig_condition_energy} depends on the signs of $\epsilon_{2}a_{2}(\T H)$ and $\epsilon_{2}a_{2}(\T L)$. The sign of the coefficient $\epsilon_{2}a_{2}(T)$ is related to the behavior of the average energy in Eq.~\eqref{SM/eq:eig_energy_asymptotic}. When this coefficient is positive, the average energy $E_{t}(T)$ approaches the equilibrium value $\langle\epsilon\rangle_{\T B}$ from above, which is an ordinary relaxation. When the coefficient is negative, the average energy approaches the equilibrium from below, exhibiting an anomalous undershooting. Let us assume for simplicity that $\epsilon_{2}a_{2}(\T H)$ and $\epsilon_{2}a_{2}(\T L)$ have the same sign, which holds for sufficiently close temperatures away from zeros of $\epsilon_{2}a_{2}(T)$. When the average energies do not undershoot, i.e., $\epsilon_{2}a_{2}(\T H),\epsilon_{2}a_{2}(\T L) > 0$, the condition in Eq.~\eqref{SM/eq:eig_condition_energy} reduces to $\vert a_{2}(\T H)\vert < \vert a_{2}(\T L)\vert$. When the average energies undershoot, i.e., $\epsilon_{2}a_{2}(\T H),\epsilon_{2}a_{2}(\T L) < 0$, the condition is equivalent to $\vert a_{2}(\T H)\vert > \vert a_{2}(\T L)\vert$. Thus, unless the average energy undershoots, the condition in Eq.~\eqref{SM/eq:eig_condition_RuLaz} is still valid for the definition of ensemble MPEs in terms of the average energy.

\subsection{Eigenmode analysis of microstate MPEs}

While Eqs.~\eqref{SM/eq:eig_condition_RuLaz} and \eqref{SM/eq:eig_condition_energy} provide concise sufficient conditions for ensemble MPEs in the asymptotic regime, they do not reveal the microscopic behavior underlying ensemble MPEs\@. To gain insight into the microscopic contributions from the eigenmode analysis, we can combine the eigenmode expansion with our results on microstate MPEs.

We first consider the definition of the ensemble MPE in terms of the average energy [Eq.~\eqref{eq:ensemble_def}], whose microscopic characterization involves the measure of microstate MPE $c_{t}(\bm{x},\bm{y})$ defined in Eq.~\eqref{eq:microstate_def}. Using Eq.~\eqref{SM/eq:eig_asymptotic}, the asymptotic behavior of the average $\bar{\epsilon}_t(\bm{x})$ reads 
\begin{equation}
\bar{\epsilon}_t(\bm{x}) \simeq \langle\epsilon\rangle_{\T B}+\exp(\lambda_{2}t)\epsilon_{2}\psi_{2}(\bm{x}),
\end{equation}
and thus, the measure $c_{t}(\bm{x},\bm{y})$ is 
\begin{equation}
c_{t}(\bm{x},\bm{y}) \simeq \exp(\lambda_{2}t)\epsilon_{2}[\psi_{2}(\bm{x})-\psi_{2}(\bm{y})][\epsilon(\bm{x})-\epsilon(\bm{y})].
\label{SM/eq:microstate_energy_eig}
\end{equation}
As discussed in the main text, our main result implies that a pair of microstates $(\bm{x},\bm{y})$ has a dominant contribution to the ensemble MPE if $c_{t}(\bm{x},\bm{y}) \piT T(\bm x)\piT T(\bm y)$ takes a large negative value. Therefore, one can numerically evaluate $\epsilon_{2}[\psi_{2}(\bm{x})-\psi_{2}(\bm{y})][\epsilon(\bm{x})-\epsilon(\bm{y})]\piT T(\bm x)\piT T(\bm y)$ using the second eigenfunctions to identify the major microscopic contribution to ensemble MPEs in the long-time regime under the assumption $\lambda_{1} > \lambda_{2} > \lambda_{3}$, without computing the time evolution of $\bar{\epsilon}_{t}(\bm{x})$.

For the definition of ensemble MPEs using the KL divergence discussed in the End Matter, we can similarly combine the eigenmode analysis with the measure of microstate MPE $\tilde{c}_{t,\theta}(\bm{x},\bm{y})$ in Eq.~\eqref{EM/eq:microstate_KL} (recall that $\theta = T$ in this context). We first expand the nonequilibrium free energy to second order in the dominant mode as
\begin{align}
f_{t}^{T}(\bm{x}) &\simeq F_{\T B}+\kB\T B\exp(\lambda_{2}t)a_{2}(T)\frac{\phi_{2}(\bm{x})}{\piT{\T B}(\bm{x})}
\nonumber \\
 &\quad-\frac{\kB\T B}{2}\exp(2\lambda_{2}t)a_{2}(T)^{2}\left[\frac{\phi_{2}(\bm{x})}{\piT{\T B}(\bm{x})}\right]^{2},
\end{align}
where we use Eq.~\eqref{SM/eq:eig_asymptotic_prob} and $\ln(1+z) \simeq z-z^{2}/2$ for $\vert z\vert \ll 1$. Averaging over $P_{t}(\bm{x}\vert\bm{y})$ using Eq.~\eqref{SM/eq:eig_asymptotic} and retaining terms through order $\exp(2\lambda_{2}t)$, we obtain the average nonequilibrium free energy starting from a single state $\bm{y}$ as
\begin{equation}
\bar{f}_{t}^{T}(\bm y) \simeq  F_{\T B}+\kB\T BV_{2}\exp(2\lambda_{2}t)\left[a_{2}(T)\psi_{2}(\bm{y})-\frac{a_{2}(T)^{2}}{2}\right],
\end{equation}
where we use $\intX x\,\phi_{2}(\bm{x}) = 0$, and we define a positive constant $V_{2} \coloneqq \intX x\,\bigl[\phi_{2}(\bm{x})\bigr]^{2}/\piT{\T B}(\bm{x})$. Inserting this expansion into Eq.~\eqref{EM/eq:microstate_KL}, we obtain the expansion of the measure of the microstate MPE $\tilde{c}_{t,\theta}(\bm{x},\bm{y})$ as
\begin{align}
\tilde{c}_{t,\theta}(\bm{x},\bm{y}) &  \simeq (\kB T^2)^{-1}(1-\T B/T)^{-1}V_{2}\exp(2\lambda_{2}t)
\nonumber \\
 & \quad\times a_{2}(T)[\psi_{2}(\bm{x})-\psi_{2}(\bm{y})]\bigl[f_{0}^{T}(\bm{x})-f_{0}^{T}(\bm{y})\bigr].
\label{SM/eq:microstate_KL_eig}
\end{align}
From our generalized result in the End Matter, a pair of states $(\bm{x},\bm{y})$ with a large negative $\tilde{c}_{t,\theta}(\bm{x},\bm{y}) \rho_\theta (\bm x ) \rho_\theta (\bm y)$ constitutes a major contribution to the ensemble MPE, with $\rho_\theta (\bm x) = \piT T(\bm x)$ in the current context. Thus, by numerically calculating the quantity $a_{2}(T)[\psi_{2}(\bm{x})-\psi_{2}(\bm{y})][f_{0}^{T}(\bm{x})-f_{0}^{T}(\bm{y})]\piT T(\bm x)\piT T(\bm y)$ from the second eigenfunctions, we can identify the primary contribution to the ensemble MPE in the asymptotic regime under the assumption $\lambda_{1} > \lambda_{2} > \lambda_{3}$.

\begin{green}
\section{Example of a larger Ising model 
\label{sec:large-system}}

\subsection{Setup and the ensemble MPE}

In this section, we investigate Example 2 of the main text (the Ising model) for larger system sizes. We will show that the ensemble MPE persists for larger system sizes and that the microscopic explanation presented in the main text remains valid in this regime.

\begin{figure}
\includegraphics[width = 1\columnwidth]{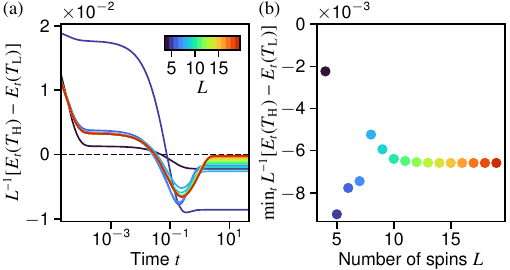}
\caption{\begin{green}System-size dependence of the ensemble MPE in a one-dimensional Ising model. We take $(\kB\T H, \kB\T L) = (2000,200)$. Color indicates the system size $L$. (a) Time evolution of the energy difference per spin, $L^{-1}[E_{t}(\T H)-E_{t}(\T L)]$. The difference becomes negative for every $L\geq4$, indicating that the ensemble MPE is present for all system sizes considered. (b) System-size dependence of the most negative value, $\min_{t}L^{-1}[E_{t}(\T H)-E_{t}(\T L)]$. This value converges to a constant as $L$ increases. \end{green}
\label{fig:system-size-evol}}
\end{figure}

We consider the same system as in the main text, but with varying numbers of spins $L$. The system consists of $2^{L}$ microstates, and the state energy is $\epsilon(\bm{x}) = 1.5\sum_{i = 1}^{L}x_{i}-6\sum_{i = 1}^{L}x_{i}x_{i+1}$ (we use $L+1\equiv1$). Here we directly solve for $P_t(\bm x\vert \bm y)$ to compute $p_t^T(\bm x)$ and $\bar\epsilon_t(\bm{x})$. This procedure is possible up to $L=19$ by exploiting the cyclic translation and spatial reflection symmetries and lumping equivalent microstates~\cite{Kemeny1960FiniteMarkov}. The size $L=19$ is large enough to infer the behavior at $L\to\infty$ in the current setup. Using stochastic simulations would allow for even larger system sizes.

Since $\epsilon(\bm{x})$ has $O(L)$ terms, the typical energy scale is $O(L)$. In particular, for a fixed temperature $T$, the equilibrium average energy $\langle\epsilon\rangle_{T} \coloneqq \sum_{\bm{x}}\epsilon(\bm{x})\piT{T}(\bm{x})$ scales as $O(L)$. Therefore, the energy per spin $L^{-1}E_{t}(T)$ is a meaningful quantity. 

We first observe the system-size dependence of the ensemble MPE\@. Figure~\ref{fig:system-size-evol}(a) shows the energy difference per spin, $L^{-1}[E_{t}(\T H)-E_{t}(\T L)]$, with fixed $\T H,\T L$ and varied system size $L$. While it behaves irregularly for $L = 4,5$, it has mostly the same shape for $L\geq6$, having a single negative peak. Thus, the ensemble MPE persists for larger system sizes. To observe the system-size dependence more clearly, we plot the minimum (most negative) value of the energy difference per spin, $\min_{t}L^{-1}[E_{t}(\T H)-E_{t}(\T L)]$, in Fig.~\ref{fig:system-size-evol}(b). This value converges to a constant for large system sizes (around $L\geq12$). This convergence is consistent with the persistence of the ensemble MPE in the $L \to \infty$ limit.

\begin{figure}
\includegraphics[width = 1\columnwidth]{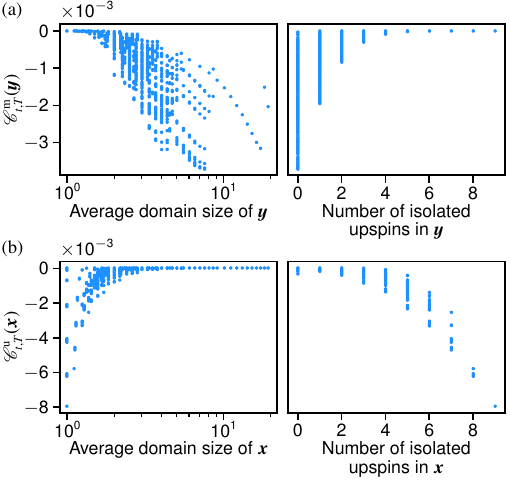}

\caption{\begin{green}Analysis of the microscopic contribution to the ensemble MPE in Fig.~\ref{fig:system-size-evol} using the summarized measures of microstate MPE, $\mathscr{C}_{t,T}^{\MS}(\bm{y})$ and $\mathscr{C}_{t,T}^{\US}(\bm{x})$. We fix $L = 19$ and $t = 0.1$, for which the ensemble MPE is present [see Fig.~\ref{fig:system-size-evol}(a)]. We take $\kB T= 1000$, which is within the temperature window $[200, 2000]$ used in Fig.~\ref{fig:system-size-evol}. (a) The measure of relative metastability $\mathscr{C}_{t,T}^{\MS}(\bm{y})$, plotted versus the average size of upspin domains (left) and the number of isolated upspins (right). Each point represents one microstate. The measure $\mathscr{C}_{t,T}^{\MS}(\bm{y})$ has a clear relation with the average domain size, while its relation to the number of isolated upspins is less clear. (b) The measure of relative instability, $\mathscr{C}_{t,T}^{\US}(\bm{x})$, plotted against the same two quantities characterizing the spin configuration. The measure $\mathscr{C}_{t,T}^{\US}(\bm{x})$ is clearly related to the number of isolated upspins, while it is not clearly related to the average domain size. \end{green}
\label{fig:system-size-stat}}
\end{figure}

\subsection{Analysis through the microstate MPE}

To analyze its microscopic contribution, we focus on the measure of microstate MPE $c_{t}(\bm{x},\bm{y})$. While we have examined individual elements of $c_{t}(\bm{x},\bm{y})$ in the main text, here we introduce appropriate sums of $c_{t}(\bm{x},\bm{y})$ to mitigate the increasing number of microstates for larger systems. Define the negative part of $c_{t}(\bm{x},\bm{y})$ by
\begin{equation}
c_{t}^{-}(\bm{x},\bm{y}) \coloneqq \min\{c_{t}(\bm{x},\bm{y}),0\}.
\end{equation}
Considering state pairs $(\bm{x},\bm{y})$ with $\epsilon(\bm x)\geq \epsilon(\bm y)$, we define two sums,
\begin{align}
\mathscr{C}_{t,T}^{\MS}(\bm{y}) &  \coloneqq \sum_{\bm{x}:\,\epsilon(\bm{x}) \geq \epsilon(\bm{y})}c_{t}^{-}(\bm{x},\bm{y})\piT T(\bm{x})\piT T(\bm{y}),
\label{SM/eq:scrC_m_def}\\
\mathscr{C}_{t,T}^{\US}(\bm{x}) &  \coloneqq \sum_{\bm{y}:\,\epsilon(\bm{y}) \leq \epsilon(\bm{x})}c_{t}^{-}(\bm{x},\bm{y})\piT T(\bm{x})\piT T(\bm{y}).
\label{SM/eq:scrC_u_def}
\end{align}
When $\mathscr{C}_{t,T}^{\MS}(\bm{y})$ takes a large negative value, the state $\bm{y}$ has microstate MPEs with many other states $\bm{x}$ with $\epsilon(\bm{x}) \geq \epsilon(\bm{y})$. This means that the state $\bm{y}$ is relatively metastable compared to many other $\bm{x}$. For this reason, we use the superscript ``m'' for ``metastable''. Similarly, when $\mathscr{C}_{t,T}^{\US}(\bm{x})$ has a large negative value, the state $\bm{x}$ has microstate MPEs with many other states $\bm{y}$ with $\epsilon(\bm{y}) \leq \epsilon(\bm{x})$, which means that $\bm{x}$ is quick to relax and relatively unstable compared to many other $\bm{y}$, represented by the superscript ``u''. In the main text, we have interpreted a state pair with large negative values of $c_{t}(\bm{x},\bm{y})\piT{T}(\bm x)\piT{T}(\bm y)$ as a major contribution to ensemble MPEs\@. As a coarse-grained version of this interpretation, we can interpret states with large negative values of either $\mathscr{C}_{t,T}^{\MS}(\bm{y})$ or $\mathscr{C}_{t,T}^{\US}(\bm{x})$ as main contributions to the ensemble MPE\@. The latter interpretation is more convenient for large systems with a huge number of microstates.

Before analyzing a large system, we revisit the findings for the $L = 6$ system in Fig.~\ref{fig:ising} in the main text and restate them using $\mathscr{C}_{t,T}^{\MS}(\bm{y})$ and $\mathscr{C}_{t,T}^{\US}(\bm{x})$. Recall that Fig.~\ref{fig:ising}(b) shows positive $c_{t}(\bm{x},\bm{y})$ in red and negative in blue, and that the figure only plots state pairs with $\epsilon(\bm{x}) \geq \epsilon(\bm{y})$. Therefore, $\mathscr{C}_{t,T}^{\MS}(\bm{y})$ is given by summing up the blue cells of Fig.~\ref{fig:ising}(b) horizontally with the weight $\piT{T}(\bm x)\piT{T}(\bm y)$. Similarly, $\mathscr{C}_{t,T}^{\US}(\bm{x})$ is obtained by summing up the blue cells vertically with the same weight. With this identification, and considering a sufficiently large $T$ so that  $\piT{T}(\bm x)\piT{T}(\bm y)$ is almost uniform, the figure shows that $\mathscr{C}_{t,T}^{\MS}(\bm{y})$ has particularly large negative values for $\bm{y} = (\uspin\uspin\uspin\uspin\dspin\dspin),(\uspin\uspin\uspin\dspin\dspin\dspin)$, and their cyclic permutations, which have consecutive upspin domains. On the other hand, $\mathscr{C}_{t,T}^{\US}(\bm{x})$ takes large negative values at $\bm{x} = (\uspin\dspin\dspin\uspin\dspin\dspin),(\uspin\dspin\uspin\dspin\dspin\dspin),(\uspin\dspin\uspin\dspin\uspin\dspin)$, and their cyclic permutations, which have isolated upspins. Thus, the ensemble MPE for $L = 6$ in Fig.~\ref{fig:ising} is attributed to these microstates with consecutive upspin domains and with isolated upspins. This is the same conclusion as in the main text, here restated in terms of the measures $\mathscr{C}_{t,T}^{\MS}(\bm{y})$ and $\mathscr{C}_{t,T}^{\US}(\bm{x})$. 

We now test whether this microscopic explanation extends to larger systems. For this purpose, we introduce two auxiliary quantities to measure whether a microstate has consecutive upspin domains and isolated upspins, respectively. The first quantity is the average size of the upspin domains in a given microstate. 
An upspin domain is a maximal consecutive sequence of upspins ``$\uspin\cdots\uspin$'' separated by a downspin (in the all-up microstate $(\uspin\uspin\cdots\uspin)$, the entire configuration forms a single upspin domain). Due to the periodic boundary condition, we treat the domains at both ends of the configuration as connected.
For example, the microstate $(\uspin\uspin\dspin\dspin\uspin\dspin\uspin\uspin\dspin\uspin)$ has three upspin domains of sizes 1, 2, and 3 (the last one exists under the periodic boundary condition), yielding an average domain size $(1+2+3)/3 = 2$. The ground state $(\dspin\dspin\cdots\dspin\dspin)$ has no upspin domain, and this average is undefined. We exclude the ground state from the analysis, which does not affect the overall trend. The second quantity is the number of isolated upspins, which counts the occurrence of a sequence
``$\dspin\uspin\dspin$'' in a given microstate, again considering the periodic boundary condition. For example, $(\uspin\dspin\uspin\dspin\uspin\dspin)$ has three isolated upspins and $(\uspin\dspin\uspin\dspin\dspin\uspin)$ has one. These quantities allow us to quantitatively characterize the spin configuration of each microstate. 

The measures of relative metastability $\mathscr{C}_{t,T}^{\MS}(\bm{y})$ and instability $\mathscr{C}_{t,T}^{\US}(\bm{x})$ have clear relations with these auxiliary quantities characterizing the spin configurations, as shown in Fig.~\ref{fig:system-size-stat} for $L = 19$. Figure~\ref{fig:system-size-stat}(a) shows that the metastability measure $\mathscr{C}_{t,T}^{\MS}(\bm{y})$ tends to have a larger negative value for microstates with larger average domain size. On the other hand, the instability measure $\mathscr{C}_{t,T}^{\US}(\bm{x})$ tends to become more negative as the number of isolated upspins increases [Fig.~\ref{fig:system-size-stat}(b)]. In this sense, microstates with larger upspin domains are relatively metastable, and those with more isolated upspins are relatively unstable.

This observation shows that the ensemble MPE for the large system ($L = 19$) is explained similarly to that for the small case ($L = 6$). Concretely, microstates with many isolated upspins have initially large energy but relax quickly (unstable), while microstates with consecutive upspin domains have initially moderate energy but relax slowly (metastable). These characteristic microstates give rise to the ensemble MPE\@.

We emphasize that the analysis based on $\mathscr{C}_{t,T}^{\MS}(\bm{y})$ and $\mathscr{C}_{t,T}^{\US}(\bm{x})$ is not limited to the current situation but is generically applicable. Whenever we can compute the time evolution of $\bar{\epsilon}_{t}(\bm{x})$, we can always compute $\mathscr{C}_{t,T}^{\MS}(\bm{y})$ and $\mathscr{C}_{t,T}^{\US}(\bm{x})$. We can then analyze the ensemble MPE by relating the measures $\mathscr{C}_{t,T}^{\MS}(\bm{y})$, $\mathscr{C}_{t,T}^{\US}(\bm{x})$ to appropriate characteristic quantities of microstates, e.g., the average domain size and the number of isolated upspins in the current example. 
The extension of Eqs.~\eqref{SM/eq:scrC_m_def} and \eqref{SM/eq:scrC_u_def} to continuous systems is also immediate. 
Overall, this analysis extends the usefulness of our universal result to large systems. 

This analysis could be a useful tool to understand the ensemble MPE in many-body systems based on the microscopic properties of microstates, which is complementary to the existing approaches to many-body MPEs based on mean-field theory~\cite{Israel2019PRX,Yang2020NonMarkovianMpemba,Yang2022MpembaEffect,Holtzman2022LandauTheory,Yaacoby2026UnderstandingTheMpemba}, macroscopic observables~\cite{Pemartin2024ShortcutsOf,Pomares2026UnravelingAnomalous,Yaacoby2026UnderstandingTheMpemba}, and simple specific forms of interactions/correlations~\cite{Ben2026MpembaEffect,Alyuruk2025ThermodynamicLimits}.
It is an interesting direction to perform this microscopic analysis in other many-body systems, possibly using stochastic simulations rather than directly calculating $P_t(\bm x\vert\bm y)$.
An immediate application would be to Ising models in two or more dimensions. As these systems exhibit phase transitions at finite temperatures, this analysis will help develop a microscopic understanding of the interplay between criticality and the MPE\@.
It is also promising to analyze the MPE in many-body particle systems in a similar manner. 
\end{green}

\section{Example of the ensemble MPE with the KL divergence 
\label{sec:example-KL}}

\begin{figure}
\includegraphics{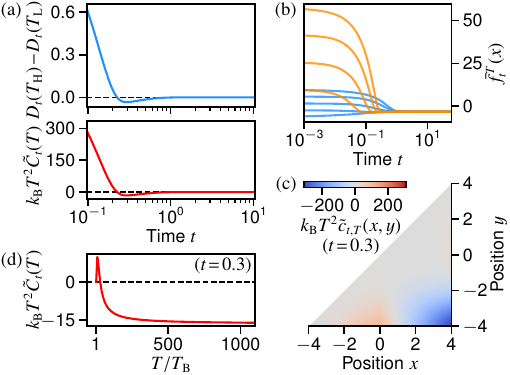}

\caption{\begin{green}Demonstration of the extended main result in the End Matter for the single-particle system (Example 1 of the main text), using the ensemble MPE defined with the KL divergence. All parameter values are the same as in Fig.~\ref{fig:continuous}. We multiply $\tilde{c}_{t,T}$ and $\tilde{C}_{t}(T)$ by $\kB T^{2}$ for a better comparison with Fig.~\ref{fig:continuous}. (a) The ensemble MPE is present, shown by the negativity of the difference of the KL divergence $D_{t}(\T H)-D_{t}(\T L)$ and the negativity of $\tilde{C}_{t}(T)$. (b) The average of the nonequilibrium free energy at time $t$ with a fixed initial state $x$, $\bar{f}_{t}^{T}(x)$, for $\kB T = 1000$. Similarly to Fig.~\ref{fig:continuous}(b), we only show integer values of $x$, and we use orange for $x\geq0$ and blue for $x < 0$. (c) The measure of microstate MPE, $\tilde{c}_{t,T}(x,y)$ at $t=0.3$ for all state pairs with $x\geq y$. Blue indicates the existence of the microstate MPE\@. (d) The averaged measure of microstate MPE $\tilde{C}_{t}(T)$ at $t=0.3$ as a function of $T$. The negativity of $\tilde{C}_{t}(T)$ is equivalent to the existence of the ensemble MPE, as established by our result. \end{green}
\label{fig:continuous_KL}}
\end{figure}

\begin{figure}
\includegraphics[width = 1\columnwidth]{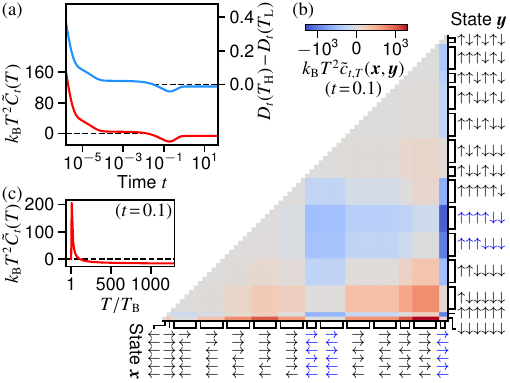} 
\caption{Demonstration of the extended main result in the End Matter for the Ising model (Example 2 of the main text), using the ensemble MPE defined with the KL divergence. All parameter values are the same as in Fig.~\ref{fig:ising}. We multiply $\tilde{c}_{t,T}$ and $\tilde{C}_{t}(T)$ by $\kB T^{2}$ in the plots. (a) Existence of the ensemble MPE, shown by a negative difference in the KL divergence $D_{t}(\T H)-D_{t}(\T L)$ and a negative value of $\tilde{C}_{t}(T)$. (b) Measure of microstate MPE $\tilde{c}_{t,T}(\bm{x},\bm{y})$ at $t = 0.1$, with blue indicating the microstate MPE\@. On the axes, we group the states that are identical up to a cyclic permutation [see the caption of Fig.~\ref{fig:ising}(b) for details]. (c) The averaged measure of microstate MPE $\tilde{C}_{t}(T)$ at $t=0.1$ as a function of $T$, whose negativity implies the existence of the ensemble MPE.
\label{fig:ising_KL}}
\end{figure}

\begin{green}
We numerically demonstrate the extended main result in the End Matter using the same example systems as in the main text. For concreteness, we adopt the definition of ensemble MPE in terms of the KL divergence [Eq.~\eqref{EM/eq:ensemble_KL_def}], i.e., the choice $\Psi_t(T)=D_t(T)$ of the monitored quantity. The corresponding measure of microstate MPE $\tilde{c}_{t,T}(\bm{x},\bm{y})$ is given in Eq.~\eqref{EM/eq:microstate_KL}. 
Note that we use $T$ and $\theta$ interchangeably in this context, hence $\tilde{c}_{t,T} = \tilde{c}_{t,\theta}$.
In the figures below, we plot $\kB T^2 \tilde{c}_{t,T}(\bm{x},\bm{y})$ and $\kB T^2\tilde{C}_t(T)$ instead of $\tilde{c}_{t,T}(\bm{x},\bm{y})$ and $\tilde{C}_{t}(T)$. As discussed in the End Matter, the measure $c_t(\bm{x},\bm{y})$ in the main text is equal to $\kB T^2 \tilde{c}_{t,T}(\bm{x},\bm{y})$ of the general theory with the choice $\Psi_t(T) = E_t(T)$. Therefore, multiplying the quantities by $\kB T^2$ is convenient for quantitative comparison with the figures in the main text.

In Fig.~\ref{fig:continuous_KL}, we present numerical results for the single-particle system (Example 1 of the main text) using the KL-divergence definition of the ensemble MPE\@. Figure~\ref{fig:continuous_KL}(a) shows that the system has the ensemble MPE in terms of the KL divergence. As discussed in the End Matter, this ensemble MPE is microscopically characterized by the microstate MPE of nonequilibrium free energy, characterized by the crossings of the average nonequilibrium free energy $\bar{f}_{t}^{T}(x)$ and $\bar{f}_{t}^{T}(y)$ from two initial microstates $x,y$. We plot $\bar{f}_{t}^{T}(x)$ for representative states in Fig.~\ref{fig:continuous_KL}(b), which indeed exhibits many crossings. The states on the right slope initially have higher nonequilibrium free energy but tend to lose it faster, as compared to the states on the left slope. In other words, the states on the left slope are relatively metastable in the sense of nonequilibrium free energy. For a more quantitative analysis of this microstate MPE, Fig.~\ref{fig:continuous_KL}(c) shows the measure of microstate MPE $\tilde{c}_{t,T}(x,y)$ in Eq.~\eqref{EM/eq:microstate_KL} for all state pairs $(x,y)$. The measure $\tilde{c}_{t,T}(x,y)$ becomes negative around $x > 1$ and $y < -1$, i.e., between $x$ on the right slope and $y$ on the left slope, as expected. By averaging this measure $\tilde{c}_{t,T}(x,y)$ over $\piT T(x)\piT T(y)$, we get the measure $\tilde{C}_{t}(T)$ in Eq.~\eqref{EM/eq:main-result}. This average becomes negative for a wide range of $T$ [Fig.~\ref{fig:continuous_KL}(d)], implying the existence of the ensemble MPE\@. \end{green}

The Ising model (Example 2 of the main text) can be analyzed similarly (Fig.~\ref{fig:ising_KL}). As shown in Fig.~\ref{fig:ising_KL}(a), the Ising model also exhibits the ensemble MPE defined with the KL divergence. We plot the corresponding measure of microstate MPE $\tilde{c}_{t,T}(\bm{x},\bm{y})$
[Eq.~\eqref{EM/eq:microstate_KL}] in Fig.~\ref{fig:ising_KL}(b). The state pairs with negative $\tilde{c}_{t,T}(\bm{x},\bm{y})$ are similar to those in Fig.~\ref{fig:ising}(b) in the main text, indicating that the microstate MPE mainly occurs for microstates with isolated upspins, i.e., $(\uspin\dspin\uspin\dspin\uspin\dspin)$, $(\uspin\dspin\uspin\dspin\dspin\dspin)$, $(\uspin\dspin\dspin\uspin\dspin\dspin)$, and their cyclic permutations, and microstates with consecutive upspin domains, i.e., $(\uspin\uspin\uspin\dspin\dspin\dspin)$, $(\uspin\uspin\uspin\uspin\dspin\dspin)$, and their cyclic permutations. In other words, in terms of the nonequilibrium free energy, the microstates with isolated upspins are relatively unstable, and the microstates with consecutive upspin domains are relatively metastable, similar to the discussion in the main text using state energy. The average of $\tilde{c}_{t,T}(\bm{x},\bm{y})$ over $\piT T(\bm{x})\piT T(\bm{y})$ becomes negative for a wide range of temperatures [Fig.~\ref{fig:ising_KL}(c)]. Thus, the ensemble MPE is present and understood by this microstate MPE\@.

Overall, each panel of Figs.~\ref{fig:continuous_KL} and \ref{fig:ising_KL} looks very similar to the corresponding panel of Figs.~\ref{fig:continuous} and \ref{fig:ising} in the main text. Therefore, the microscopic behavior behind the ensemble MPEs in terms of the KL divergence in Figs.~\ref{fig:continuous_KL} and \ref{fig:ising_KL} is similar to that behind the ensemble MPEs in terms of the energy in Figs.~\ref{fig:continuous} and \ref{fig:ising}, except that the average state energy $\bar{\epsilon}_{t}(\bm{x})$ is replaced by the average nonequilibrium free energy $\bar{f}_{t}^{T}(\bm{x})$. In this way, our extended main result provides a universal microscopic characterization of the ensemble MPE with a general definition, similarly to the specific definition of ensemble MPE discussed in the main text. 

\onecolumngrid
\clearpage

\end{document}